\documentclass[aps,prd,reprint,superscriptaddress,nofootinbib,longbibliography,floatfix]{revtex4-2}
\usepackage{amsmath,amssymb,bm,graphicx,booktabs}
\usepackage{microtype}
\usepackage[colorlinks=true,allcolors=blue]{hyperref}
\graphicspath{{figure3/}}
\newcommand{\Rcal}{\mathcal R}
\newcommand{\dd}{\mathrm d}
\newcommand{\orb}[1]{\mathrm{#1}}
\newcommand{\orbitCs}{\mathrm{C}_{\rm s}}

\newcommand{\orbitCin}{\mathrm{C}_{\rm u}^{\rm in}}
\newcommand{\orbitCout}{\mathrm{C}_{\rm u}^{\rm out}}
\newcommand{\rin}{r_*^{\rm in}}
\newcommand{\rout}{r_*^{\rm out}}
\newcommand{\rcirc}{r_*}
\begin{document}
\title{Novel orbital structures and repulsive effects induced by spindle deformation of Kerr}
\author{Yan Liu}
\email{yanliu@ytu.edu.cn}
\affiliation{Department of Physics, Yantai University, 30 Qingquan Road, Yantai 264005, China}
\author{Hong-Da Lyu}
\email{hongdalyu@buaa.edu.cn}
\affiliation{Key Laboratory of Particle Physics and Particle Irradiation (MOE), Institute of Frontier and Interdisciplinary Science, Shandong University, Qingdao, Shandong 266237, China}
\author{Shoulong Li}
\email{shoulongli@hunnu.edu.cn}
\affiliation{Department of Physics, Key Laboratory of Low Dimensional Quantum Structures and Quantum Control of Ministry of Education, and Institute of Interdisciplinary Studies, Hunan Normal University, Changsha, 410081, China}
\affiliation{Hunan Research Center of the Basic Discipline for Quantum Effects and Quantum Technologies, Hunan Normal University, Changsha, 410081, China}
\date{October 2026}
\begin{abstract}
We investigate the effects of vacuum spindle deformations on the equatorial motion of spinning test particles in two Ricci-flat spacetimes obtained by demagnetizing the original and genuine Kerr–Bertotti–Robinson (KBR) black holes. In both spacetimes, the spindle deformation can give rise to an additional branch of unstable circular orbits, leading to novel orbital structures absent in Kerr and both KBR spacetimes in the spinless limit. In particular, bound and outer deflecting orbits can coexist at the same energy, total angular momentum, and particle spin. The additional unstable branch also allows for outer homoclinic orbits and heteroclinic orbits connecting two unstable circular orbits at distinct radii. As the deformation reaches a critical value, the innermost and outermost stable circular orbits merge, resulting in the disappearance of stable circular motion and the associated bound orbits. The critical deformation depends primarily on the black hole spin and is only weakly affected by the particle spin. Furthermore, the effective radial gravitational force measured by zero-angular-momentum observers can reverse sign at large radii, giving rise to an outer repulsive region where circular geodesics remain possible owing to frame dragging. For weak deformations, the orbital dynamics in the two spacetimes are nearly indistinguishable except near the whirling limit. For rapidly rotating black holes with strong deformations, however, the two geometries can differ even in whether they admit stable bound orbits. These orbital features may serve as dynamical signatures of vacuum spindle deformations, distinguishing their effects from those of external magnetic fields.

\end{abstract}
\maketitle
\raggedbottom
\makeatletter
\gdef\tocmax@pagenum{1.8em}
\makeatother
\tableofcontents
\section{Introduction}
\label{sec:introduction}

Black holes are among the most important laboratories for strong-field gravity. Horizon-scale images~\cite{EventHorizonTelescope:2019dse,EventHorizonTelescope:2022wkp} probe the geometry near black holes through the propagation of light, while X-ray observations of accreting black holes~\cite{Brenneman:2006hw} probe this geometry through the orbital motion of the emitting matter. The Kerr metric~\cite{Kerr:1963ud}, which provides the simplest description of an isolated rotating black hole, serves as a natural theoretical framework for studying these strong field phenomena. Astrophysical black holes are generally embedded in magnetized environments, as evidenced by the recent polarimetric observations of Sgr~A*~\cite{EventHorizonTelescope:2024hpu,EventHorizonTelescope:2024rju}. Consequently, potential deviations from the predictions of the Kerr geometry may arise from both environmental effects and intrinsic deformations of the black hole geometry. An important question in strong-field tests of gravity is therefore whether these two effects can be distinguished through the motion of massive particles and the propagation of light. The prevalence of magnetic fields in astrophysical environments also motivates the use of the Kerr-Melvin metric~\cite{Ernst:1976mzr,Ernst:1976bsr} as a model for rotating black holes immersed in an external magnetic field. Notably, the Kerr and Kerr-Melvin solutions are related by a magnetic Harrison transformation~\cite{Ernst:1976mzr,Ernst:1976bsr,Gibbons:2013yq}: Kerr-Melvin is obtained by magnetizing Kerr, while the inverse transformation demagnetizes Kerr-Melvin back to Kerr.

Recently, Podolsk\'y and Ovcharenko~\cite{Podolsky:2025tle} constructed a new rotating black hole immersed in a Bertotti-Robinson-type magnetic field, known as the Kerr-Bertotti-Robinson (KBR) black hole, which has since attracted considerable attention. This solution was subsequently shown to carry a special electric charge, and was generalized to a broader family that includes a genuinely uncharged KBR black hole~\cite{Ovcharenko:2026tos}. As in the demagnetization of Kerr-Melvin into Kerr, Ma and L\"u (ML)~\cite{Ma:2026otg,Ma:2026gdn} applied the inverse magnetic Harrison transformation to these KBR solutions and obtained two distinct families of Ricci-flat rotating black holes, referred to as ML1 and ML2, respectively. These two families are not related by simple coordinate transformations for generic nonzero rotation and deformation parameters. Interestingly, while Kerr and KBR are of Petrov type D, Kerr-Melvin and the ML solutions are generically of type I. Unlike the Kerr-Melvin case, where demagnetization restores Kerr, the vacuum counterparts of the KBR solutions retain nontrivial remnants of the magnetic transformation, which manifest as spindle deformations of the Kerr geometry. Moreover, both KBR and ML spacetimes share the similar asymptotic behaviors. This raises an interesting question of whether dynamical effects associated with an external magnetic field can be distinguished from those arising from an intrinsic deformation of the vacuum geometry.

Recent investigations of hidden symmetries under magnetic Harrison transformations~\cite{Li:2026hqm} have revealed a hierarchy in the preservation and breaking of Hamilton-Jacobi separability. In particular, while the null Hamilton-Jacobi equation is exactly separable in the KBR spacetime~\cite{Gray:2025lwy}, its separability in the ML geometry survives only perturbatively at the leading nontrivial order ${\cal O}(B^2)$~\cite{Lyu:2026pqh}, a regime of particular interest when the remnant deformation is relatively small~\cite{Yu:2026tqk}. Here $B$ characterizes the vacuum remnant of the magnetic field after demagnetization.



The orbital consequences of these new geometries have already attracted
attention. Studies of KBR have addressed geodesics, photon orbits, and
shadows \cite{Wang:2025vsx,Wan:2026lca}, as well as orbital and gravitational-wave
signatures, energy extraction and thermodynamics in KBR and its nonrotating limit \cite{Li:2025rtf,Xamidov:2026kqs,Hu:2026slp,Wang:2026srw,Wang:2026fdj,Wang:2026czl}.
For the spindle-deformed spacetime, timelike
and null geodesics and black hole shadows have been investigated\cite{Lyu:2026pqh}. Their
circular-orbit analysis identifies an outermost stable circular orbit
(OSCO), so that stable circular orbits lie in a finite interval between
the OSCO and the innermost stable circular orbit (ISCO). Complementary
studies of the static deformation have placed weak-field constraints on
the geometry \cite{Yu:2026tqk}. The finite outer limit of stable circular
motion is especially important, which suggests that the deformation
can also reorganize the bound and deflecting trajectories associated
with these circular orbits.

Geodesics provide the first description of this orbital structure, but
intrinsic spin introduces an additional coupling to spacetime curvature.
This coupling changes the motion of a rotating test body and is relevant
to the collisional Penrose process \cite{Maeda:2018hfi}, high-energy
particle collisions \cite{Armaza:2015eha,An:2017hby}, and the description
of compact companions for future gravitational-wave observations
\cite{Piovano:2020zin,Piovano:2021iwv,Cui:2025bgu}. Extending the geodesic
analysis to spinning particles can therefore reveal how the body's
internal angular momentum modifies the orbital effects of the spindle
deformation.

At pole--dipole order, this extension is governed by the
Mathisson--Papapetrou--Dixon (MPD) equations
\cite{Mathisson:1937zz,Papapetrou:1951pa,Dixon:1964cjb}, together with a
condition specifying the representative center of mass. We adopt the
Tulczyjew--Dixon (TD) condition \cite{Tulczyjew1959,Costa:2014nta}. 
Within this framework, circular orbits and their small-spin corrections
have been studied extensively in Schwarzschild and Kerr
\cite{Suzuki:1997by,Jefremov:2015gza,Lukes-Gerakopoulos:2017vkj}.
Hamiltonian formulations \cite{Barausse:2009aa,Witzany:2019nml} and
applications to other black hole backgrounds
\cite{Zhang:2017nhl,Conde:2019juj,Chen:2024sbc,Du:2024ujg}
have further clarified the role of spin--curvature coupling.
Of particular relevance here is the spinning particle analysis of KBR
by Zhang and Wei \cite{Zhang:2025ole}.
Pulsars orbiting supermassive black holes provide a
particularly promising astrophysical laboratory for
probing strong-field gravity. Millisecond pulsars can
be modeled as spinning test particles within the MPD
framework~\cite{Kimpson:2020hny}, while their pulse
arrival times encode information about both their
orbital dynamics and the propagation of electromagnetic
signals. Recent studies have demonstrated the potential
of pulsar timing for precision measurements of black hole
spacetimes~\cite{Hu:2024blq,Hu:2026zcb}.
These astrophysical considerations motivate us to
investigate whether the orbital motion of spinning
particles can distinguish the effects of an external
magnetic field from those of an intrinsic deformation
of the vacuum geometry.

The physical role of circular orbits becomes clearer when they are
considered together with the noncircular trajectories that approach or
surround them. In Kerr,
periodic and homoclinic orbits are organized by the roots of the radial
potential \cite{Levin:2008mq,Levin:2008yp,Perez-Giz:2008ajn,
Compere:2021bkk,Liu:2023tcy}; related classifications have been used for
periodic geodesics in deformed rotating backgrounds \cite{Guo:2025scs}.
An outer unstable circular orbit can change these connections by providing
a second limiting orbit for bound motion. Outer homoclinic and
heteroclinic connections are known, for example, in Schwarzschild--de Sitter
dynamics \cite{Kunst:2015hsa}. Their appearance in the spindle-deformed
geometry brings these questions into a rotating, Ricci-flat setting and
motivates a joint study of circular, periodic, and deflecting motion.

In this work, we consider neutral spinning particles confined to the
equatorial plane, with their spin aligned or antialigned with the rotation
axis. Using the radial potential at fixed black hole mass and spin, we
trace how the spindle deformation and particle spin change both the
circular orbits and the allowed regions of noncircular motion. We find
that the ISCO and OSCO merge at a critical deformation, eliminating the
stable circular orbits and the associated periodic bound motion.
The additional outer structure also permits outer homoclinic and
heteroclinic trajectories, together with outer deflecting motion that can
coexist with bound motion at the same energy and angular momentum.
These orbit families persist in the spinless limit, identifying the
background geometry as their origin, while particle spin shifts their
parameters and critical connections. We further examine the attractive
and repulsive response of stationary probes to relate the orbital
behavior to the radial properties of the geometry.

The paper is organized as follows. Section~\ref{sec:spindle} reviews the
two Ricci-flat rotating black hole families, and Sec.~\ref{sec:mpd} derives the radial
potential for aligned spinning particles. Sections~\ref{sec:circular},
\ref{sec:periodic}, and \ref{sec:deflecting} discuss circular, periodic,
and deflecting motion, respectively. Section~\ref{sec:repulsion} examines
the repulsive effect of the spindle deformation and its relation to
these orbit families. Section~\ref{sec:solution-II-comparison} presents
the ML2 results and compares the two families. We conclude in
Sec.~\ref{sec:conclusion}.

\section{Two Ricci-flat rotating black hole families}
\label{sec:spindle}

\subsection{Solution ML1}

We use the equivalent compact form of ML1 given in
Ref.~\cite{Ma:2026gdn} in the
thermodynamic coordinates $(t,r,x,\phi)$ with $x=\cos\theta$,
\begin{widetext}
\begin{align}
&\dd s_{\rm I}^2={D\over\mathcal L\Omega^4}
 \left({\Xi\over P_0}+{a\mathcal M\over D}\Theta\right)^2
 -{(1-x^2)PQ\mathcal L\over D}\Theta^2
 +\mathcal L\left({\dd r^2\over Q}+{\dd x^2\over(1-x^2)P}\right),
  \label{eq:metric}\\
&\Theta=\lambda_1\dd t-\kappa(\dd\phi+B\lambda_2\dd t),\qquad \Xi=\dd\phi+B\lambda_2\dd t.\\
&D=Pr^4(1-x^2)-a^2Qx^4, \qquad P_0=\frac{2I_2(I_1^2+B^2\mu^2)}{I_1^2(1+\sqrt{I_2})},\qquad
 \kappa=\frac{2a}{(1+\sqrt{I_2})P_0}.
 \label{eq:aux}\\
 &\Sigma=r^2+a^2x^2,\quad I_1=1-\tfrac12 B^2a^2,\quad I_2=1-B^2a^2,\quad
 P=1+B^2\left({\mu^2I_2\over I_1^2}-a^2\right)x^2,\\
 &\Delta=\left(1-{B^2\mu^2I_2\over I_1^2}\right)r^2
 -{2\mu I_2\over I_1}r+a^2,\qquad
 Q=(1+B^2r^2)\Delta,\qquad
 \Omega=\sqrt{1+B^2r^2-B^2x^2\Delta},\\
 &\mathcal M=-\frac12\left[Pr^2(1-x^2)
 (1+\Omega-x\partial_x\Omega)+Qx^2(1+\Omega-r\partial_r\Omega)\right],
 \label{eq:M-function}\\
 &\mathcal L={r^2(1+\Omega-r\partial_r\Omega)^2
 +a^2x^2(1+\Omega-x\partial_x\Omega)^2\over4\Omega^2}.
 \label{eq:L-function}
\end{align}
\end{widetext}

Where $(\mu,a,B)$ are the integration parameters.

The inner and outer horizon radii are given by solving $\Delta=0$,
\begin{equation}
 r_\pm=\frac{\mu I_2/I_1\pm\sqrt{\mu^2I_2/I_1^2-a^2}}
 {1-B^2\mu^2I_2/I_1^2}.
 \label{eq:horizon}
\end{equation}
For the principal rotating branch we take $B\geq0$, $a\geq0$, $\mu>0$ and
\begin{equation}
 |Ba|<1,\qquad \frac{I_1a}{\sqrt{I_2}}\leq\mu<\frac{I_1}{B\sqrt{I_2}}.
 \label{eq:domain}
\end{equation}
The lower mass bound on $\mu$ is the extremal limit. For $a=0$, the formal root $r_-=0$ does not
describe a second regular horizon. The expressions at $B=0$ are understood by continuity
and recover the Kerr horizons.

To specify the thermodynamic frame, introduce
\begin{align}
 \alpha&=\sqrt{1-B^2a^2},\qquad \beta=\sqrt{1+B^2r_+^2},\nonumber\\
 c_0&=\alpha^2\beta-2\alpha+\beta,\nonumber\\
 \gamma^2&=(1+\alpha+\alpha^2-\alpha^3)\beta^2
            +2(\alpha-1)\alpha\beta-2\alpha .
\end{align}
On the positive-real branch,
\begin{align}
 \lambda_1&=\frac{2\alpha(\alpha+1)(\beta^2-1)-\gamma^2}
 {\gamma\sqrt{\beta(\alpha+1)c_0}},\nonumber\\
 \lambda_2&=-\frac{\sqrt{\beta(1-\alpha)c_0}}
 {(\alpha+1)(\beta^2-1)\gamma}
 \big[(\alpha+1)^2\beta^2-2\alpha\beta-2\alpha\big].
 \label{eq:lambdas}
\end{align}
Then the integration parameters are related to the mass $M$ and spin $\chi$ of the black hole by the charge map below, which gives $\mu=M$ and $a=\chi M$ in the Kerr limit.
\begin{align}
 M&=\frac{\gamma(\beta-\alpha)\sqrt{(\alpha+1)(\beta^2-1)}}
 {2\beta^{3/2}c_0^{3/2}B},\nonumber\\
 \chi&=\frac{(\alpha+1)\beta c_0\sqrt{(1-\alpha^2)(\beta^2-1)}}
 {\gamma^2(\beta-\alpha)}.
 \label{eq:physical-map}
\end{align}

The closure of the principal map satisfies $BM\leq3\sqrt3/8\approx0.650$. At fixed $\chi$, the inverse reaches the fold shown in FIG.~\ref{fig:domain}.
The absolute endpoint $(\alpha,\beta)=(1/2,2)$ has $\lambda_1=0$; the calculations
use the regular interior of this branch.

We work in a smooth Lorentzian exterior patch with $r>r_+$, $P>0$, $\Omega^2>0$,
and $g_{\phi\phi}>0$, using finite orbital endpoints within this domain.
The distributional-source analysis of related static geometries
\cite{Herdeiro:2026jem} leaves the global completion of the rotating solution open.

On the equatorial plane $x=0$ ($\theta=\pi/2$), retain the thermodynamic
coordinates of Eq.~\eqref{eq:metric} and define
$\Omega_0(r)\equiv\Omega(r,0)=\sqrt{1+B^2r^2}$.
The nonzero four-dimensional metric components on this plane are
\begin{widetext}
\begin{align}
 g_{tt}={}&-\frac{\Delta(1+\Omega_0)^2}{4r^2\Omega_0^2}
              (\lambda_1-\kappa B\lambda_2)^2
 +\frac{4}{r^2(1+\Omega_0)^2}
 \left[\frac{r^2B\lambda_2}{P_0}
       -\frac{a(1+\Omega_0)}2(\lambda_1-\kappa B\lambda_2)\right]^2,
 \label{eq:equatorial-tt}\\
 g_{t\phi}={}&\frac{\kappa\Delta(1+\Omega_0)^2}{4r^2\Omega_0^2}
              (\lambda_1-\kappa B\lambda_2)
 +\frac{4}{r^2(1+\Omega_0)^2}
 \left[\frac{r^2B\lambda_2}{P_0}
       -\frac{a(1+\Omega_0)}2(\lambda_1-\kappa B\lambda_2)\right]
 \left[\frac{r^2}{P_0}+\frac{\kappa a(1+\Omega_0)}2\right],
 \label{eq:equatorial-tphi}\\
 g_{\phi\phi}={}&-\frac{\kappa^2\Delta(1+\Omega_0)^2}{4r^2\Omega_0^2}
 +\frac{4}{r^2(1+\Omega_0)^2}
 \left[\frac{r^2}{P_0}+\frac{\kappa a(1+\Omega_0)}2\right]^2,
 \label{eq:equatorial-phiphi}\\
 g_{rr}={}&\frac{r^2(1+\Omega_0)^2}{4\Omega_0^6\Delta},
 \qquad
 g_{xx}=\frac{r^2(1+\Omega_0)^2}{4\Omega_0^4}.
 \label{eq:equatorial-rx}
\end{align}
\end{widetext}
These expressions follow directly from the complete metric at $x=0$.
Along an equatorial worldline $\dd x=0$, so its induced line element is
\begin{equation}
 \dd s_{\rm eq}^2=g_{tt}\dd t^2+2g_{t\phi}\dd t\,\dd\phi
                  +g_{rr}\dd r^2+g_{\phi\phi}\dd\phi^2.
 \label{eq:equatorial-line}
\end{equation}
The component $g_{xx}(r,0)=g_{\theta\theta}(r,\pi/2)$ normalizes the spin
normal to the plane and enters the four-dimensional determinant.

\subsection{Solution ML2}
\label{sec:solution-II}

The symbols $(\mu,a)$ in each family denote its own integration parameters.
We use the positive-$\Omega$ branch of ML2 in
Ref.~\cite{Ma:2026gdn}. The metric below includes the constant
$B^4/16$ rescaling of the original seed. Introduce
\begin{widetext}
\begin{align}
 k=1+B^2\mu^2,\qquad h=\sqrt{1-a^2B^2k},\qquad
 \Delta_{\rm II}=k(r^2+a^2)-2\mu r,\nonumber\\
 I_{\rm II}=B^2r^2+(1-B^2\mu r)^2,\qquad
 Q_{\rm II}=I_{\rm II}\Delta_{\rm II},\nonumber\\
 P_{\rm II}=1+B^2x^2(\mu^2-a^2k^2),\qquad
 \Omega_{\rm II}=\sqrt{I_{\rm II}-B^2x^2\Delta_{\rm II}}.
 \label{eq:II-functions}
\end{align}
In the regular thermodynamic Killing coordinates, define the one-forms
\begin{equation}
 \Theta_{\rm II}={\dd t\over h^2\sqrt{k}}-
 {2a\,\dd\phi\over h^2k},\qquad
 \Psi_{\rm II}=-{h^2\over k}\,\dd\phi.
 \label{eq:II-oneforms}
\end{equation}
The full metric is
\begin{align}
 \dd s_{\rm II}^2={D_{\rm II}\over\bar{\mathcal L}_{\rm II}\Omega_{\rm II}^4}
 \left(\Psi_{\rm II}+{a\bar{\mathcal M}_{\rm II}\over D_{\rm II}}\Theta_{\rm II}\right)^2
 -{(1-x^2)P_{\rm II}Q_{\rm II}\bar{\mathcal L}_{\rm II}\over D_{\rm II}}\Theta_{\rm II}^2
 +\bar{\mathcal L}_{\rm II}
 \left({\dd r^2\over Q_{\rm II}}+
 {\dd x^2\over P_{\rm II}(1-x^2)}\right),
 \label{eq:II-metric}\\
 D_{\rm II}=(r^2-a^2)^2(1-x^2)P_{\rm II}
 -a^2(1+x^2)^2Q_{\rm II},\nonumber\\
 \bar{\mathcal L}_{\rm II}={h^2\over4\Omega_{\rm II}^2}
 \left\{\left[r(h+\Omega_{\rm II})-(r^2-a^2)\partial_r\Omega_{\rm II}\right]^2
 +a^2\left[x(h+\Omega_{\rm II})-(1+x^2)\partial_x\Omega_{\rm II}\right]^2\right\},
 \label{eq:II-L}\\
 \bar{\mathcal M}_{\rm II}={h^3\over2}
 \left[P_{\rm II}(r^2-a^2)(1-x^2)
 (h+\Omega_{\rm II}-x\partial_x\Omega_{\rm II})
 +(1+x^2)Q_{\rm II}(h+\Omega_{\rm II}-r\partial_r\Omega_{\rm II})\right].
 \label{eq:II-M}
\end{align}
\end{widetext}
The barred functions are $B^4/16$ times the corresponding functions in
the source metric. This form incorporates its rescaling and coordinate
transformation while remaining regular in the Kerr limit. All metric
components follow by expanding the two one-form squares. The
four-dimensional metric is differentiated before imposing $x=0$.

\begin{figure*}[t]
\begin{minipage}[t]{0.48\textwidth}
\centering
 \includegraphics[width=\linewidth]{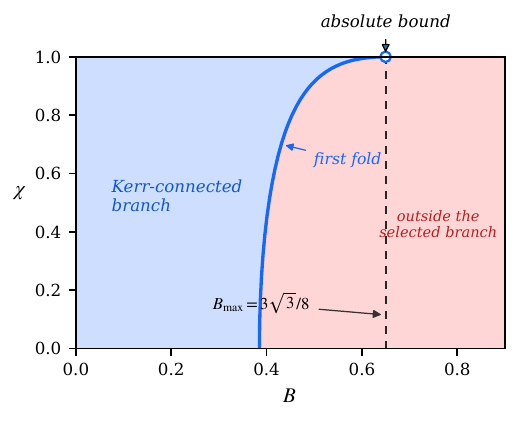}
 \caption{Kerr-connected background domain of ML1 in the $(B,\chi)$ plane with $M=1$.
The blue curve marks the first fold of the parameter map; the shaded regions
are inside and outside this branch. The dashed line gives the absolute bound
$B=3\sqrt3/8$, attained at the degenerate open endpoint.}
 \label{fig:domain}
\end{minipage}\hfill
\begin{minipage}[t]{0.48\textwidth}
\centering
\includegraphics[width=\linewidth]{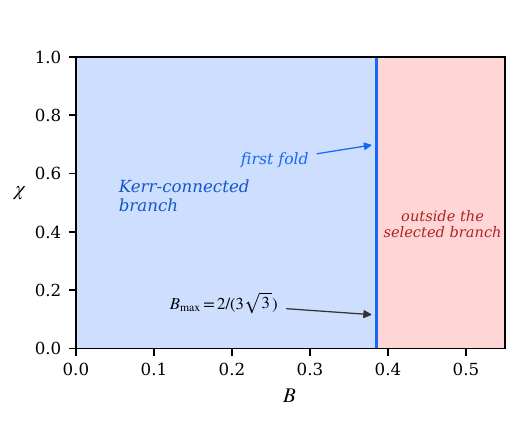}
\caption{ML2 background domain at $M=1$.
The Kerr-connected mass-map branch $1\leq k<3/2$ requires
$0\leq B<2/(3\sqrt3)$ and $0\leq\chi<1$.
The blue vertical line is the first mass-map fold; the upper edge
is the extremal black hole limit. The pink region exceeds the
maximum allowed $BM$ of this mass map and does not depict its
second inverse branch.}
\label{fig:II-domain}
\end{minipage}
\end{figure*}

The mass and black hole angular momentum simplify to
\begin{equation}
 M={\mu\over k^{3/2}},\qquad
 J_{\rm BH}={\mu a\over k^2},\qquad \chi={ak\over\mu}.
 \label{eq:II-charges}
\end{equation}
At fixed $M$ and $\chi$, the inverse map therefore obeys
\begin{equation}
 (BM)^2={k-1\over k^3},\qquad
 \mu=Mk^{3/2},\qquad a=\chi M\sqrt{k}.
 \label{eq:II-inverse}
\end{equation}
We follow the branch $1\leq k<3/2$ connected continuously to Kerr.
Since $\dd[(BM)^2]/\dd k=(3-2k)/k^4$, the first mass-map fold
occurs at $k=3/2$, or $BM=2/(3\sqrt3)\simeq0.385$, independently
of $\chi$. FIG~\ref{fig:II-domain} therefore has a vertical fold
boundary, in contrast to the spin-dependent fold of ML1 in
FIG.~\ref{fig:domain}. The algebraic inverse with $k>3/2$ is not
used here; it is not represented by the shaded region beyond the
maximum $BM$. The horizons are
\begin{equation}
 r_\pm={\mu\pm\sqrt{\mu^2-a^2k^2}\over k}
 =M\sqrt{k}\left(1\pm\sqrt{1-\chi^2}\right).
 \label{eq:II-horizons}
\end{equation}
For the selected black hole branch the exterior is free of naked CTCs.
ML2 can have additional distant ergoregions near the rotation
axis \cite{Ma:2026gdn}; our trajectories remain in its equatorial sector.

An exact check is supplied by the static limit
\begin{equation}
 r_{\rm II}={r_{\rm I}\over1+B^2\mu r_{\rm I}},\qquad a=0.
 \label{eq:static-map}
\end{equation}
On the common coordinate patch the thermodynamic metrics agree under
this pullback. Covariance then extends the equivalence to the TD
equations, including finite particle spin. We therefore compare the
rotation-dependent results using both the conserved charges and the
equatorial circumferential radius
\begin{equation}
 R_{\rm circ}(r)=\sqrt{g_{\phi\phi}(r,0)}.
 \label{eq:circ-radius}
\end{equation}
This is the proper circumference of the axial orbit divided by $2\pi$.
An orbit plotted as $(R_{\rm circ}\cos\phi,R_{\rm circ}\sin\phi)$ is a
circumference-based projection, rather than an isometric embedding of a
spatial slice. Comparisons use the two thermodynamic frames specified
above; neither is normalized by a flat asymptotic region.

Unless explicitly stated otherwise, the circular, periodic, deflecting,
and stationary-probe results in Secs.~\ref{sec:circular}--\ref{sec:repulsion}
refer to ML1. The MPD reduction below applies to either metric;
the corresponding ML2 results and the comparison are collected
in Sec.~\ref{sec:solution-II-comparison}.

\section{MPD equations and the radial potential}
\label{sec:mpd}

A spinning test particle deviates from geodesic motion through its coupling to
curvature. In the pole--dipole approximation its equations of motion are
\cite{Mathisson:1937zz,Papapetrou:1951pa,Dixon:1964cjb}
\begin{align}
 \frac{Dp^\mu}{\dd\tau}&=-\frac12R^\mu{}_{\nu\alpha\beta}u^\nu S^{\alpha\beta},\nonumber\\
 \frac{DS^{\mu\nu}}{\dd\tau}&=p^\mu u^\nu-p^\nu u^\mu,
 \label{eq:MPD}
\end{align}
where $p^\mu$, $S^{\mu\nu}$, and $u^\mu=\dd X^\mu/\dd\tau$ are the four-momentum,
antisymmetric spin tensor, and tangent to the worldline. We close the system with
the TD condition \cite{Tulczyjew1959,Costa:2014nta},
\begin{equation}
 p_\mu S^{\mu\nu}=0.
 \label{eq:SSC}
\end{equation}
The particle mass and spin magnitude are conserved,
\begin{equation}
 p^\mu p_\mu=-m^2,\qquad \frac12S^{\mu\nu}S_{\mu\nu}=S^2.
 \label{eq:norms}
\end{equation}

We consider motion on $x=0$ ($\theta=\pi/2$), with spin perpendicular to the
equatorial plane. The aligned sector has $p^x=0$ and $S^{\mu x}=0$. Its spin vector is
\begin{equation}
 s^\mu=(0,0,S/\sqrt{g_{xx}},0),
 \label{eq:spin-vector}
\end{equation}
Constructing
$S^{\mu\nu}=m^{-1}\epsilon^{\mu\nu\rho\sigma}p_\rho s_\sigma$ gives
\begin{align}
 S^{tr}&=\frac{S p_\phi}{m}\sqrt{\frac{g_{xx}}{-g}}=-S^{rt},\nonumber\\
 S^{t\phi}&=-\frac{S p_r}{m}\sqrt{\frac{g_{xx}}{-g}}=-S^{\phi t},\nonumber\\
 S^{r\phi}&=\frac{S p_t}{m}\sqrt{\frac{g_{xx}}{-g}}=-S^{\phi r},
 \label{eq:spin-components}
\end{align}
where $g$ is the determinant of the background metric on the equatorial plane.
For a Killing vector $\xi^\mu$, the conserved charge is
$C_\xi=p_\mu\xi^\mu+\tfrac12S^{\mu\nu}\nabla_\mu\xi_\nu$.
With $E=-C_{\partial_t}$ and $J=C_{\partial_\phi}$, Eq.~\eqref{eq:spin-components}
gives the conserved energy and total angular momentum
\begin{align}
 E&=-p_t+\frac{S}{2m}\sqrt{\frac{g_{xx}}{-g}}
       \bigl(g_{tt,r}p_\phi-g_{t\phi,r}p_t\bigr),\nonumber\\
 J&=p_\phi+\frac{S}{2m}\sqrt{\frac{g_{xx}}{-g}}
       \bigl(g_{\phi\phi,r}p_t-g_{t\phi,r}p_\phi\bigr).
 \label{eq:charges}
\end{align}
Here a comma followed by $r$ denotes a radial derivative. Solving Eq.~\eqref{eq:charges} for the covariant
momentum gives
\begin{equation}
 p_t=-\frac{E-\frac{S}{2m}\sqrt{\frac{g_{xx}}{-g}}
                    (E g_{t\phi,r}+J g_{tt,r})}
 {1+\frac{S^2g_{xx}}{4m^2(-g)}
                    [g_{tt,r}g_{\phi\phi,r}-(g_{t\phi,r})^2]},
 \label{eq:pT}
\end{equation}
and
\begin{equation}
 p_\phi=\frac{J+\frac{S}{2m}\sqrt{\frac{g_{xx}}{-g}}
                    (E g_{\phi\phi,r}+J g_{t\phi,r})}
 {1+\frac{S^2g_{xx}}{4m^2(-g)}
                    [g_{tt,r}g_{\phi\phi,r}-(g_{t\phi,r})^2]}.
 \label{eq:pPhi}
\end{equation}
In the spinless limit these expressions reduce to $p_t=-E$ and $p_\phi=J$. The corresponding
contravariant components are
\begin{align}
 p^t&=\frac{g_{t\phi}p_\phi-g_{\phi\phi}p_t}
               {g_{t\phi}^2-g_{tt}g_{\phi\phi}},\nonumber\\
 p^\phi&=\frac{g_{t\phi}p_t-g_{tt}p_\phi}
               {g_{t\phi}^2-g_{tt}g_{\phi\phi}}.
 \label{eq:tangential-momenta}
\end{align}
We define the mass-normalized radial potential as
\begin{align}
 \Rcal(r)&\equiv(p^r/m)^2\nonumber\\
 &=\frac{g_{\phi\phi}p_t^2-2g_{t\phi}p_tp_\phi+g_{tt}p_\phi^2}
 {m^2g_{rr}(g_{t\phi}^2-g_{tt}g_{\phi\phi})}-\frac{1}{g_{rr}},
 \label{eq:R}
\end{align}
so that $p^r=\pm m\sqrt{\Rcal}$ and $p_r=g_{rr}p^r$. With the parameter
choice $p_\mu u^\mu=-m$, the TD momentum--velocity relation is
\begin{equation}
 u^\mu=\frac1m\left[p^\mu+
 \frac{2S^{\mu\nu}R_{\nu\rho\kappa\lambda}p^\rho S^{\kappa\lambda}}
 {4m^2+R_{\alpha\beta\gamma\delta}S^{\alpha\beta}S^{\gamma\delta}}\right].
 \label{eq:TD}
\end{equation}

Future direction and timelikeness are checked directly through $u^t>0$ and
\begin{equation}
 u_\mu u^\mu=g_{tt}(u^t)^2+2g_{t\phi}u^t u^\phi
              +g_{rr}(u^r)^2+g_{\phi\phi}(u^\phi)^2<0.
 \label{eq:timelike}
\end{equation}

\section{Spinning particle motion in ML1}
We now study the spinning particle motion in the background of ML1. Instead of $E$, $J$, and $S$, we use the dimensionless energy, total angular momentum, and the particle spin with
\[
 e\equiv\frac{E}{m},\qquad j\equiv\frac{J}{mM},\qquad s\equiv\frac{S}{mM}.
\]

In Table~\ref{tab:orbit-taxonomy}, we classify the orbits based on the analysis of root structures of the radial potential $\Rcal$ in Eq.~\eqref{eq:R}. We highlight the additional orbit classes by comparing them with the Kerr geodesic classification of~\cite{Compere:2021bkk} and with our spinning particle results at $B=0$.

\begin{table*}[t]
\caption{Orbit classes and representative exterior roots for $B>0$.
$N_{\rm ext}$ counts distinct root locations outside $r_+$.
Repeated-root equalities retain the four-root continuation labels; two
surviving simple roots are relabeled $r_1<r_2$.
Closed endpoints denote finite turns, and open multiple-root endpoints
denote asymptotic approach.}
\label{tab:orbit-taxonomy}
\begin{ruledtabular}
\footnotesize
\setlength{\tabcolsep}{3pt}
\renewcommand{\arraystretch}{1.13}
\begin{tabular}{p{0.31\textwidth}p{0.065\textwidth}p{0.325\textwidth}p{0.235\textwidth}}
Class & $N_{\rm ext}$ & Root condition or representative ordering & Radial range\\
\hline
Plunging & 0 & $\Rcal>0$, no exterior turning root & $r_+<r<\infty$\\
Trapped & 2, 3, or 4 & $r_1$ is the first simple exterior root & $r_+<r\leq r_1$\\
Bound & 4 & $r_+<r_1<r_2<r_3<r_4$ & $r_2\leq r\leq r_3$\\
Stable circular ($\orbitCs$) & 3 & $r_2=r_3=\rcirc$, $\Rcal_{,rr}(\rcirc)<0$ & $r=\rcirc$\\
Inner unstable circular ($\orbitCin$) & 1, 2, or 3 & $r_1=r_2=\rin$, $\Rcal_{,rr}(\rin)>0$ & $r=\rin$\\
Outer unstable circular ($\orbitCout$) & 1, 2, or 3 & $r_3=r_4=\rout$, $\Rcal_{,rr}(\rout)>0$ & $r=\rout$\\
Inner homoclinic ($\orb{IH}$) & 3 & $r_1=r_2=\rin<r_3<r_4$ & $\rin<r\leq r_3$\\
Outer homoclinic ($\orb{OH}$) & 3 & $r_1<r_2<r_3=r_4=\rout$ & $r_2\leq r<\rout$\\
Heteroclinic ($\orb{HC}$) & 2 & $r_1=r_2=\rin<r_3=r_4=\rout$ & $\rin<r<\rout$\\
Outer deflecting ($\orb{OD}$) & 4 & $r_+<r_1<r_2<r_3<r_4$; $r_4$ continues from the split $\orbitCout$ double root & $r_4\leq r<\infty$\\
Outer deflecting ($\orb{OD}$) & 2 & $r_+<r_1<r_2$; the outer simple root continues from the split $\orbitCout$ double root & $r_2\leq r<\infty$\\
Inner deflecting ($\orb{ID}$) & 2 & $r_+<r_1<r_2$; $r_2$ continues from the split $\orbitCin$ double root & $r_2\leq r<\infty$\\
Outer whirling deflecting ($\orb{OWD}$) & 1, 2, or 3 & Double root $\rout$; no root beyond it & $\rout<r<\infty$\\
Inner whirling deflecting ($\orb{IWD}$) & 1 & Isolated double root $\rin$ & $\rin<r<\infty$\\
Inner whirling trapped ($\orb{IWT}$) & 1, 2, or 3 & Double root $\rin$; no root between $r_+$ and $\rin$ & $r_+<r<\rin$\\
Outer whirling trapped ($\orb{OWT}$) & 1 & Isolated double root $\rout$ & $r_+<r<\rout$\\
Innermost stable circular orbits (ISCO) & 2 & $r_1=r_2=r_3=\rin=\rcirc<r_4$ & $r=\rin=\rcirc$\\
Outermost stable circular orbits (OSCO) & 2 & $r_1<r_2=r_3=r_4=\rcirc=\rout$ & $r=\rcirc=\rout$\\
Merger stable circular orbits (MSCO) & 1 & $r_1=r_2=r_3=r_4=r_M$ & $r=r_M$\\
\end{tabular}
\end{ruledtabular}
\end{table*}

\subsection{Circular motion}
\label{sec:circular}

The radial potential of circular motion satisfies
\begin{equation}
 \Rcal=\Rcal_{,r}=0.
 \label{eq:circular}
\end{equation}

\begin{figure*}[tp]
 \includegraphics[width=\textwidth]{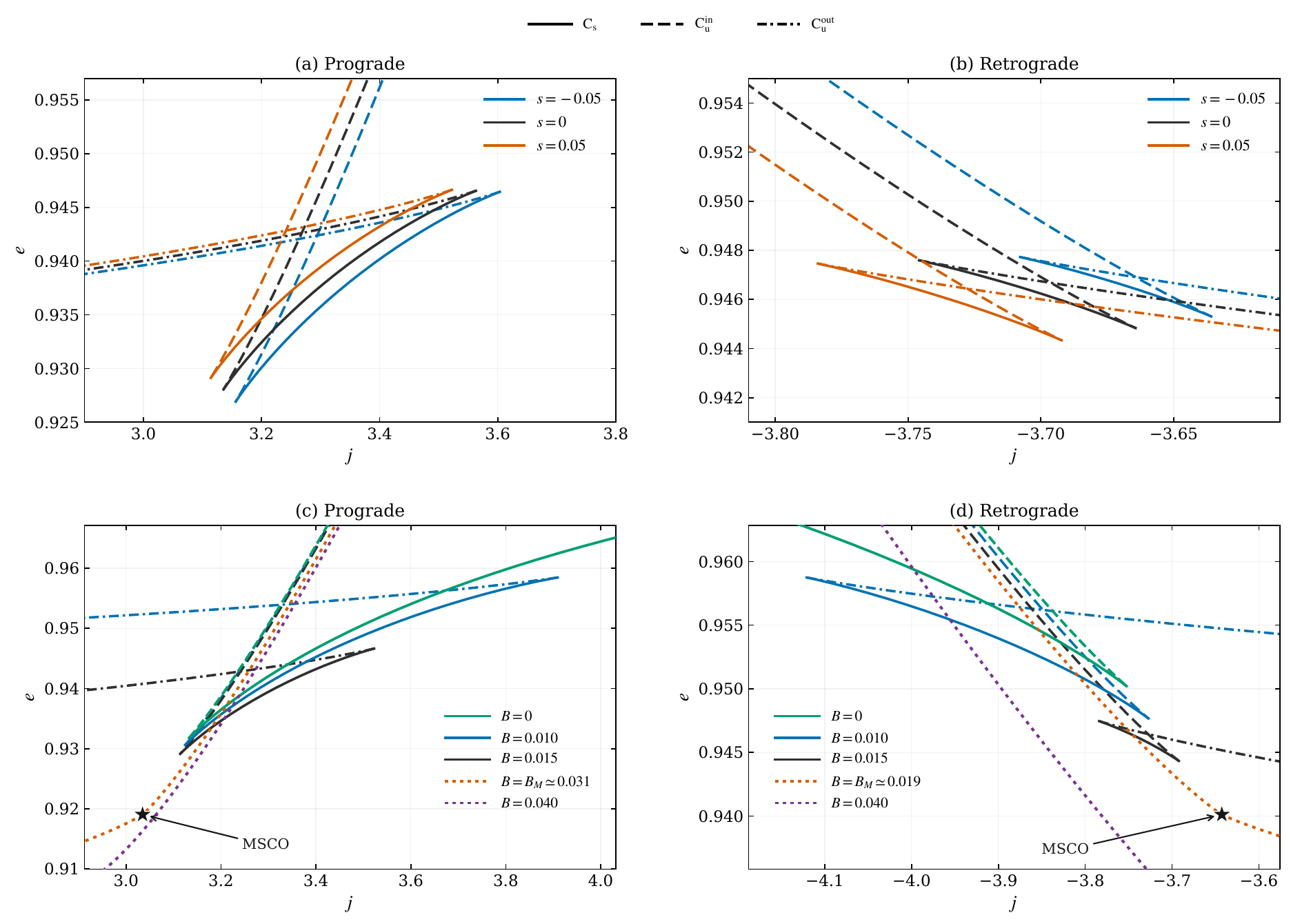}
 \caption{Circular branches in the $(j,e)$ plane at $\chi=0.3$, where (a) and (b) are plotted with $B=0.015$, and (c) and (d) with $s=0.05$. The merger values are $B_M\approx0.031$ (prograde, left) and
$B_M\approx0.019$ (retrograde, right).
Solid, dashed, and dash-dotted curves denote $\orbitCs$, $\orbitCin$, and
$\orbitCout$; dotted curves correspond to $B=B_M$ and $B=0.040$.
Stars locate the individual MSCO points.}
 \label{fig:charge-branches}
\end{figure*}

Note that stable circular orbits satisfy $\Rcal_{,rr}<0$, while unstable circular orbits satisfy $\Rcal_{,rr}>0$. In FIG.~\ref{fig:charge-branches}, we show the distribution of the circular motion in the phase space of $e$ and $j$. As is well known, in the Kerr case with $B=0$, there is only one branch of unstable circular motion. The angular momentum of stable circular motion $\orbitCs$ diverges as the orbital energy $e\to 1$. However, with nonzero deformation $B>0$, another branch of unstable circular motion appears, and confines $\orbitCs$ into a finite region together with the original branch. At each curve in FIG.~\ref{fig:charge-branches}, where both unstable branches exist at the same angular momentum, the new branch has the larger orbital radius. Therefore, we denote the new outer branch as $\orbitCout$, and the original inner one as $\orbitCin$. Increasing particle spin shifts the entire shape of the three circular branches, raises the energy of prograde motion, and  lowers the retrograde one.

\begin{figure*}[tp]
 \includegraphics[width=\textwidth]{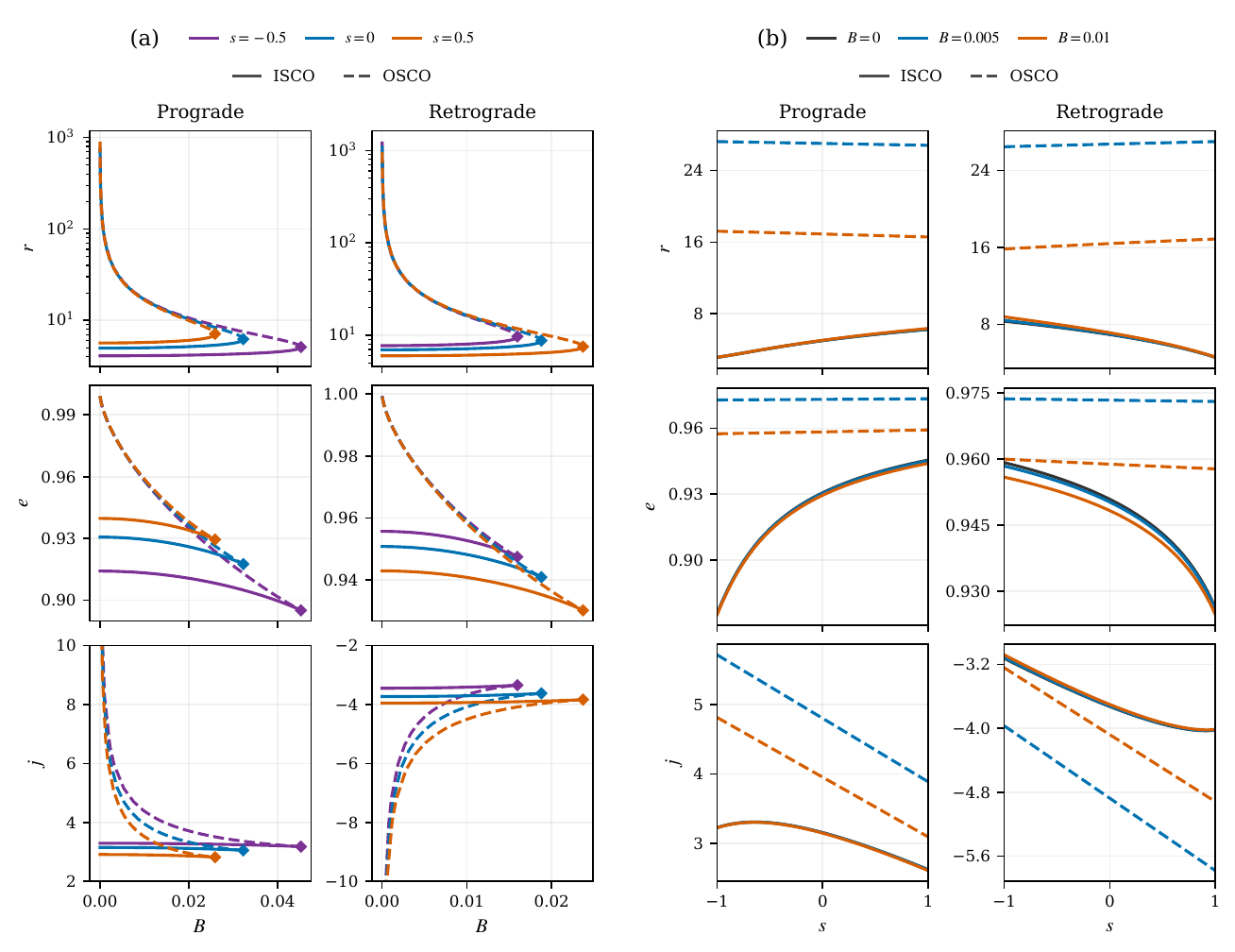}
 \caption{Prograde and retrograde ISCO (solid) and OSCO (dashed) at $\chi=0.3$. Diamonds mark the ISCO--OSCO mergers.
The $B=0$ curves give the Kerr ISCO.}
 \label{fig:circular}
\end{figure*}

The ISCO and OSCO are defined by Eq.~\eqref{eq:circular} together with $\Rcal_{,rr}=0$.  In FIG.~\ref{fig:charge-branches}, OSCO appears together with $\orbitCout$, occurs at the intersection of $\orbitCout$ and $\orbitCs$, while ISCO is the cross point of $\orbitCin$ and $\orbitCs$. FIG.~\ref{fig:circular} shows how the radii, conserved energy and angular momentum of ISCO and OSCO vary with the background deformation and particle spin. Particle spin affects ISCO radius and energy more strongly than OSCO, while OSCO angular momentum remains more sensitive to the spin correction than ISCO. With small $B$ and $s$, the ISCO radius can be expanded as
\begin{equation}
 r_{\rm ISCO}=r_K+c_s^rs+c_{B^2}^rB^2+c_{B^2s}^rB^2s+O(s^2,B^4),
 \label{eq:isco-expansion}
\end{equation}
with
\begin{align}
 c_s^r={}&\frac{4\varsigma(\sqrt{3r_K-2}-1)}{3\sqrt{r_K}},\nonumber\\
 c_{B^2}^r={}&\frac{r_K}{36}\big[36r_K^3-12r_K^2\sqrt{3r_K-2}-27r_K^2\nonumber\\
 &\hspace{17mm}-4r_K\sqrt{3r_K-2}+52r_K-18\big],\nonumber\\
 c_{B^2s}^r={}&\frac{\varsigma}{9\sqrt{r_K}}\big[33r_K^3\sqrt{3r_K-2}-12r_K^3\nonumber\\
 &-26r_K^2\sqrt{3r_K-2}+8r_K^2-8r_K\sqrt{3r_K-2}\nonumber\\
 &+5r_K+12\sqrt{3r_K-2}-12\big],
 \label{eq:coefficients}
\end{align}
where $\varsigma=+1$ and $-1$ denote prograde and retrograde motion,
respectively, and $r_K$ denotes the ISCO radius in Kerr spacetime, which obeys
\begin{equation}
 r_K^2-6r_K+8\varsigma\chi\sqrt{r_K}-3\chi^2=0.
 \label{eq:kerr-isco}
\end{equation}
Note that with $B\to0$, OSCO moves to far infinity, and thus disappears together with $\orbitCout$.

Besides, FIG.~\ref{fig:circular} shows that increasing $B$ moves the ISCO outward and the OSCO inward until the two branches meet.
At this merger the radial potential satisfies
\begin{equation}
 \Rcal=\Rcal_{,r}=\Rcal_{,rr}=\Rcal_{,rrr}=0,
 \qquad \Rcal_{,rrrr}\ne0.
 \label{eq:fourfold}
\end{equation}
We call this coalescence the merger stable circular orbit (MSCO), with
parameters $(r_M,e_M,j_M,B_M)$. For finite $s$, elimination of the spin-dependent Killing system produces lengthy expressions. We therefore give the analytic conditions for $s=0$, and solve Eq.~\eqref{eq:fourfold} numerically. The conserved energy and angular momentum of spinless MSCO are given by
\begin{widetext}
\begingroup\small
\begin{align}
 j_M={}&\frac{\varsigma(1+\sqrt{I_2})}{2B_MP_0}
 \sqrt{\frac{4[3\Omega_M+7-2\sqrt{25-9(\Omega_M-1)^2}]}
 {15(\Omega_M+1)}}\nonumber\\
 &+\frac{a}{2(1+\sqrt{I_2})P_0}
 \sqrt{\frac{4\mu I_2(\Omega_M+1)^2
 [24\Omega_M^2-3\Omega_M+4-(6\Omega_M-1)\sqrt{25-9(\Omega_M-1)^2}]}
 {15I_1r_M(\Omega_M-1)^2[\Omega_M+4+\sqrt{25-9(\Omega_M-1)^2}]}} ,
 \label{eq:merger-j}\\
 e_M={}&\frac{\lambda_1}{4}
 \sqrt{\frac{4\mu I_2(\Omega_M+1)^2
 [24\Omega_M^2-3\Omega_M+4-(6\Omega_M-1)\sqrt{25-9(\Omega_M-1)^2}]}
 {15I_1r_M(\Omega_M-1)^2[\Omega_M+4+\sqrt{25-9(\Omega_M-1)^2}]}}\nonumber\\
 &-\frac{\varsigma\lambda_1B_Ma}{4}
 \sqrt{\frac{4[3\Omega_M+7-2\sqrt{25-9(\Omega_M-1)^2}]}
 {15(\Omega_M+1)}}-B_M\lambda_2j_M ,
 \label{eq:merger-e}
\end{align}
where $\Omega_M\equiv\Omega_0(r_M)=\sqrt{1+B_M^2r_M^2}$, and $\varsigma=+1$ for prograde motion, $\varsigma=-1$ for retrograde motion. The MSCO radius and critical deformation satisfy
\begin{align}
 1-\frac{B_M^2\mu^2}{I_1^2}
 ={}&\frac{\mu}{I_1r_M}
 \frac{(2\Omega_M^3+\Omega_M^2-4\Omega_M+2)
 \sqrt{25-9(\Omega_M-1)^2}-8\Omega_M^4+9\Omega_M^3-14\Omega_M+8}
 {(\Omega_M-1)^2[\Omega_M+4+\sqrt{25-9(\Omega_M-1)^2}]} ,
 \label{eq:merger-background-one}\\
 2B_M^2a^2
 &+\frac{4\varsigma B_Ma}{15}
 \sqrt{\frac{\begin{gathered}
 \mu I_2(\Omega_M+1)
 [24\Omega_M^2-3\Omega_M+4-(6\Omega_M-1)\sqrt{25-9(\Omega_M-1)^2}]\\[-1pt]
 {}\times[3\Omega_M+7-2\sqrt{25-9(\Omega_M-1)^2}]
 \end{gathered}}
 {I_1r_M(\Omega_M-1)^2[\Omega_M+4+\sqrt{25-9(\Omega_M-1)^2}]}}
 \nonumber\\
 &=
 \frac{2\mu I_2(\Omega_M+1)
 [132\Omega_M^3-127\Omega_M^2+163\Omega_M-68
 -(58\Omega_M^2-55\Omega_M+17)\sqrt{25-9(\Omega_M-1)^2}]}
 {15I_1r_M(\Omega_M-1)^2[\Omega_M+4+\sqrt{25-9(\Omega_M-1)^2}]} .
 \label{eq:merger-background-two}
\end{align}
\endgroup
\end{widetext}

\begin{figure*}[p]
 \includegraphics[width=\textwidth,height=0.82\textheight,keepaspectratio]{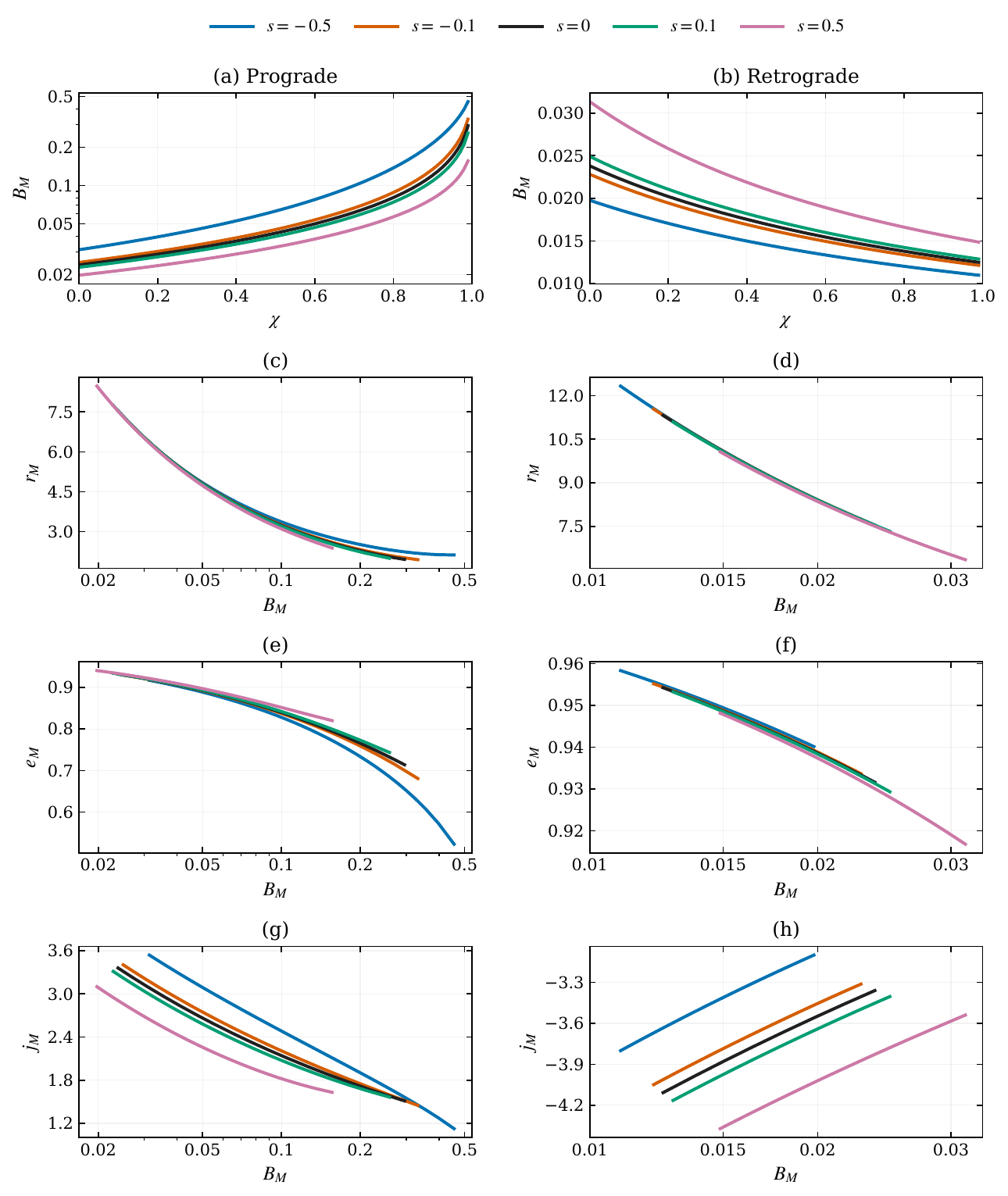}
 \caption{MSCO parameters for different values of particle spin $s$.
Left and right columns show prograde and retrograde motion.
The first row gives $B_M(\chi)$ for $0\leq\chi\leq0.99$; subsequent rows give
$r_M,e_M,j_M$ at those same merger solutions, parametrized by $B_M$.
Thus $\chi$ varies along every curve.}
 \label{fig:merger-loci}
\end{figure*}

In FIG.~\ref{fig:merger-loci}(a) and (b), we show the dependence of the critical deformation $B_M$ on the black hole spin $\chi$ for different values of the particle spin $s$. For prograde motion, $B_M$ increases with $\chi$ at fixed $s$ and decreases with $s$ at fixed $\chi$. Both trends are reversed for retrograde motion. The corresponding radius $r_M$, energy $e_M$, and total
angular momentum $j_M$ of the MSCO are shown as functions
of $B_M$ in FIG.~\ref{fig:merger-loci}(c)-(h). Each curve is obtained by varying $\chi$ at fixed $s$.
For both prograde and retrograde motion, larger values
of $B_M$ correspond to smaller values of $r_M$, $e_M$,
and $|j_M|$.

\subsection{Periodic motion}
\label{sec:periodic}

Let $e_{\rm s}(j)$, $e_{\rm in}(j)$, and $e_{\rm out}(j)$ denote the orbital energies of $\orbitCs$, $\orbitCin$ and $\orbitCout$ at fixed $s,\chi,B$. The bound motion in
FIG.~\ref{fig:charge-branches} is confined to the triangular region bounded by the three circular orbital classes, satisfying
\begin{equation*}
 e_{\rm s}(j)<e<\min\{e_{\rm in}(j),e_{\rm out}(j)\}.
\end{equation*}
At fixed $j$, the lower boundary of the bound region is
$e=e_s(j)$. The upper boundary is set by the smaller of
$e_{\rm in}(j)$ and $e_{\rm out}(j)$.
Two vertices of this region in the $(j,e)$ plane lie at the
endpoints of the stable circular branch $C_s$, where it meets
$C_u^{\rm in}$ at the ISCO and $C_u^{\rm out}$ at the OSCO.
The two unstable circular branches intersect at the third vertex,
$(j_{\rm eq},e_{\rm eq})$, where
$e_{\rm eq}=e_{\rm in}(j_{\rm eq})=e_{\rm out}(j_{\rm eq})$.
The two unstable circular orbits have distinct radii.
If $\mathcal{R}>0$ between these radii, a heteroclinic orbit
connects the two circular orbits.

As shown in FIG.~\ref{fig:charge-branches}, increasing $B$ brings the ISCO and OSCO together and shrinks the region of bound motion in the $(j,e)$ plane. At $B_M$,  all three
vertices merge at $(j_M,e_M)$, and the radial potential
has a fourfold root. The radially stable circular branch
and the associated periodic bound orbits then disappear.
For retrograde motion, the merger occurs at a smaller
value of $B$, leaving a range of deformations in which
only prograde bound motion is possible.

\begin{figure*}[tp]
 \includegraphics[width=0.92\textwidth]{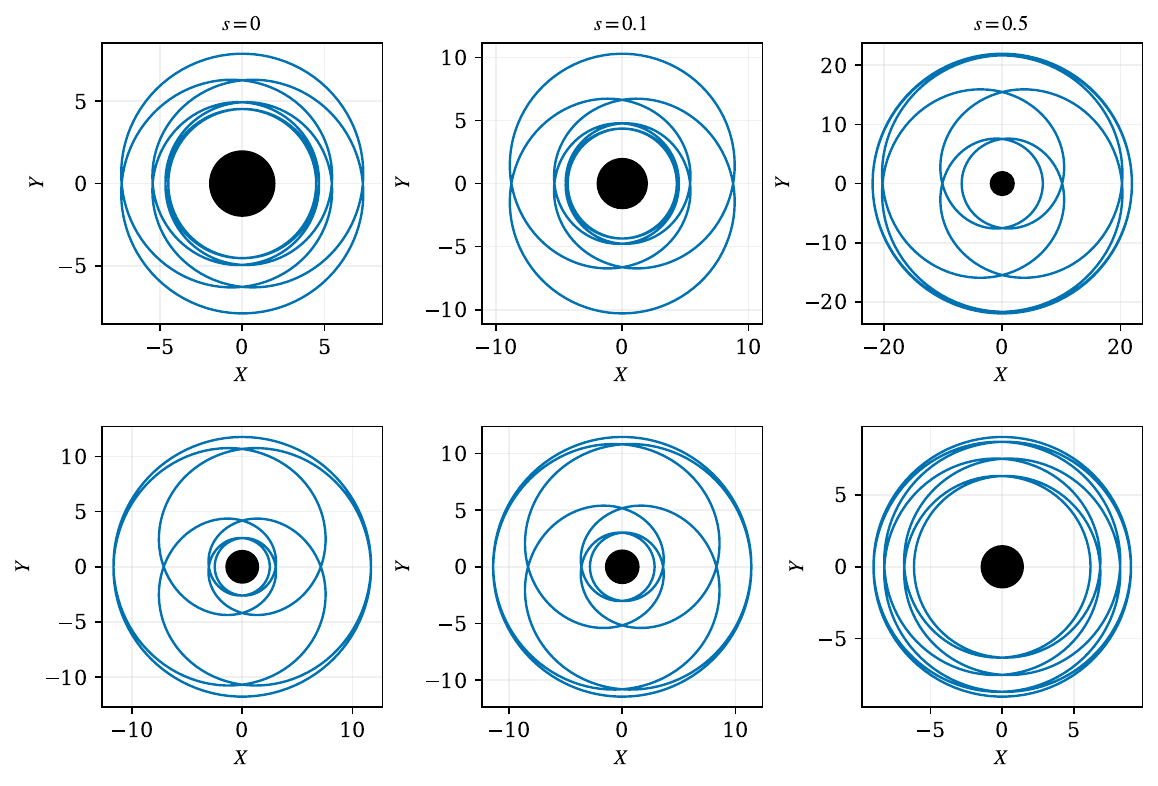}
 \caption{Periodic orbits with $(z,w,v)=(2,2,1)$ and
$s=0,0.1,0.5$ from left to right.
Top: $(\chi,B,j)=(0.3,0.01,3.2)$.
Bottom: $(\chi,B,j)=(0.9,0.03,2.4)$.
For each orbit, $e$ is determined by the resonance condition
$q=5/2$ in Eq.~\eqref{eq:periodic}.
The coordinates are $X=r\cos\phi$ and $Y=r\sin\phi$, with equal axis scales.
Black disks indicate the horizons.}
 \label{fig:periodic}
\end{figure*}

Bound motion occupies a connected allowed interval between two turning points. For a prograde periodic motion with periapsis $r_p$ and apoapsis $r_a$, the azimuth
accumulated over one radial cycle, $\Delta\phi_r$, determines the resonance parameter
\begin{equation}
 \Delta\phi_r=2\int_{r_p}^{r_a}\frac{u^\phi}{u^r}\,\dd r,
 \qquad q=\frac{\Delta\phi_r}{2\pi}-1=w+\frac vz.
 \label{eq:periodic}
\end{equation}
The integral is taken on the outgoing motion. Rational values of $q$ select periodic bound orbits. For a primitive periodic orbit, $z$ is the
number of leaves, $w$ the additional revolutions per radial cycle, and $v$ the
successive-vertex advance. This frequency-ratio classification
is used for both geodesic and spinning particle motion
\cite{Xamidov:2026kqs,Bravo-Gaete:2026com}. FIG.~\ref{fig:periodic} exhibits different spin responses at the
same periodic resonance. At fixed $j$, increasing positive $s$ enlarges the outer excursion in
the top row, whereas the bottom-row orbit becomes more annular.
The response depends on the available radial interval as well as the particle spin.

\begin{figure*}[tp]
 \includegraphics[width=0.96\textwidth]{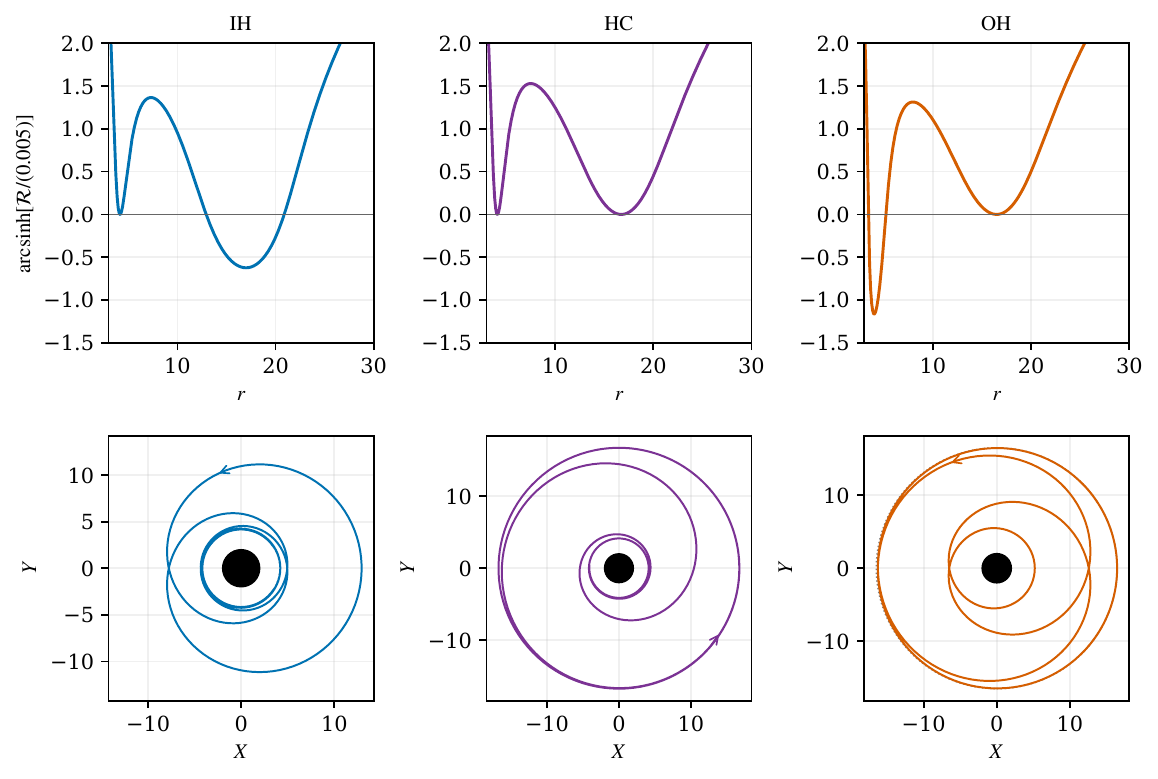}
 \caption{The radial potential and trajectories of inner homoclinic, heteroclinic, and outer homoclinic
orbits at $(\chi,B,s)=(0.3,0.015,0.1)$.
The angular momenta are $j=3.2,j_{\rm eq},3.25$, respectively; energies equal
the relevant unstable circular orbital energy, with $j_{\rm eq}$ fixed by
Eq.~\eqref{eq:heteroclinic}.
Black disks mark the horizons.}
 \label{fig:separatrix}
\end{figure*}

In FIG.~\ref{fig:separatrix}, we compare inner homoclinic, heteroclinic, and outer homoclinic trajectories. When $e_{\rm in}<e_{\rm out}$, the periapsis of the periodic motion becomes a double root. Then the periodic orbital motion near the periapsis turns to asymptotically approach $\orbitCin$ inward at $\rin$, with a finite apoapsis outside it. This is
the familiar ordering of a Kerr homoclinic orbit \cite{Liu:2023tcy}, which we denote here as inner homoclinic ($\orb{IH}$) motion. When $e_{\rm in}>e_{\rm out}$, the outer turning point becomes double instead. The trajectory asymptotically approaches $\orbitCout$ outward at $\rout$, with a finite periapsis inside it. Thus we denote it as outer homoclinic ($\orb{OH}$) motion.

\begin{figure*}[tp]
 \includegraphics[width=0.94\textwidth]{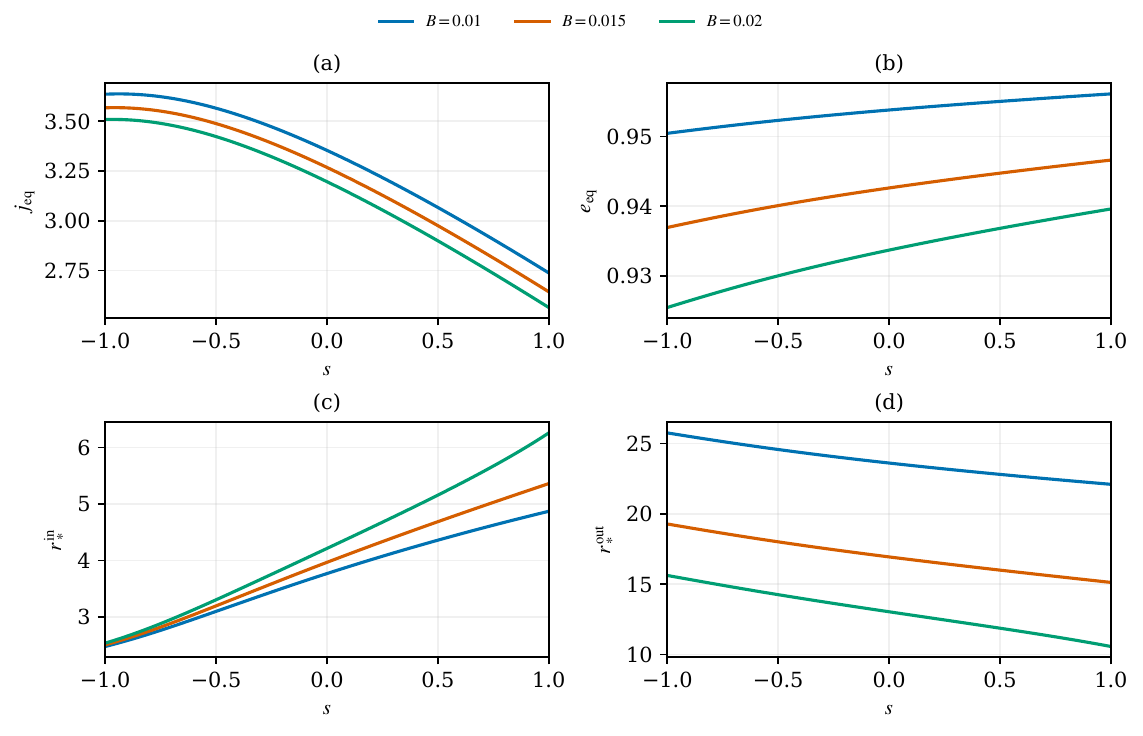}
 \caption{Spin dependence of the heteroclinic connection
at $\chi=0.3$, for $B=0.01,0.015,0.02$.
Plots (a)--(d) show $j_{\rm eq},e_{\rm eq},\rin,\rout$, obtained together
from Eq.~\eqref{eq:heteroclinic} over $-1\leq s\leq1$.}
 \label{fig:connection-response}
\end{figure*}

At $j=j_{\rm eq}$, the inner and outer unstable circular orbits share the
energy $e_{\rm eq}=e_{\rm in}=e_{\rm out}$. Both the periapsis and apoapsis merge with their adjacent roots into two double roots, the inner and outer unstable circular orbits, $\rin$ and $\rout$, at which the radial potential satisfies
\begin{align}
 \Rcal(\rin;e,j)&=\Rcal_{,r}(\rin;e,j)=0,\nonumber\\
 \Rcal(\rout;e,j)&=\Rcal_{,r}(\rout;e,j)=0,\qquad \rin<\rout.
 \label{eq:heteroclinic}
\end{align}
Since $\Rcal>0$ between $\rin$ and $\rout$, a trajectory can connect the two circular orbits in this region. An outgoing trajectory  asymptotically approaches $\orbitCin$ at $\rin$ in the infinite past, and asymptotically approaches
$\orbitCout$ at $\rout$ in the infinite future. The incoming solution reverses these endpoints. We denote such trajectories as heteroclinic ($\orb{HC}$) orbits.
FIG.~\ref{fig:connection-response} shows how spin displaces the connection
in charge space and changes the separation of its limiting circles.
The weakly nonmonotonic angular momentum at large negative spin illustrates
the nonlinear response of this family.

\subsection{Deflecting motion}
\label{sec:deflecting}

\begin{figure*}[tp]
 \includegraphics[width=0.96\textwidth]{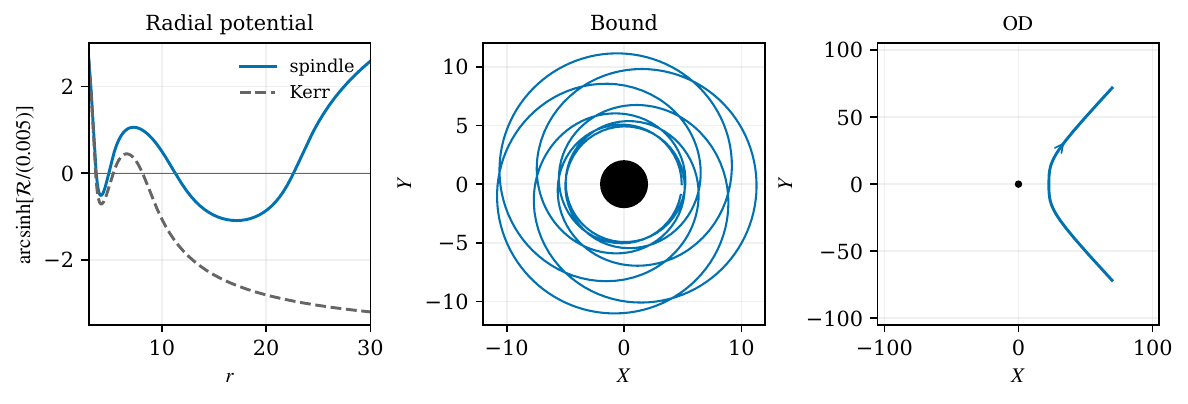}
 \caption{Coexistence of bound and outer deflecting motion at the same
$(\chi,B,s,e,j)=(0.3,0.015,0.1,0.94,3.2)$.
Left: radial potential comparing with the Kerr bound case.
Middle: the bound motion.
Right: the outer deflecting motion. Black disks mark the horizons.}
 \label{fig:disconnected}
\end{figure*}

\begin{figure*}[tp]
 \includegraphics[width=0.96\textwidth]{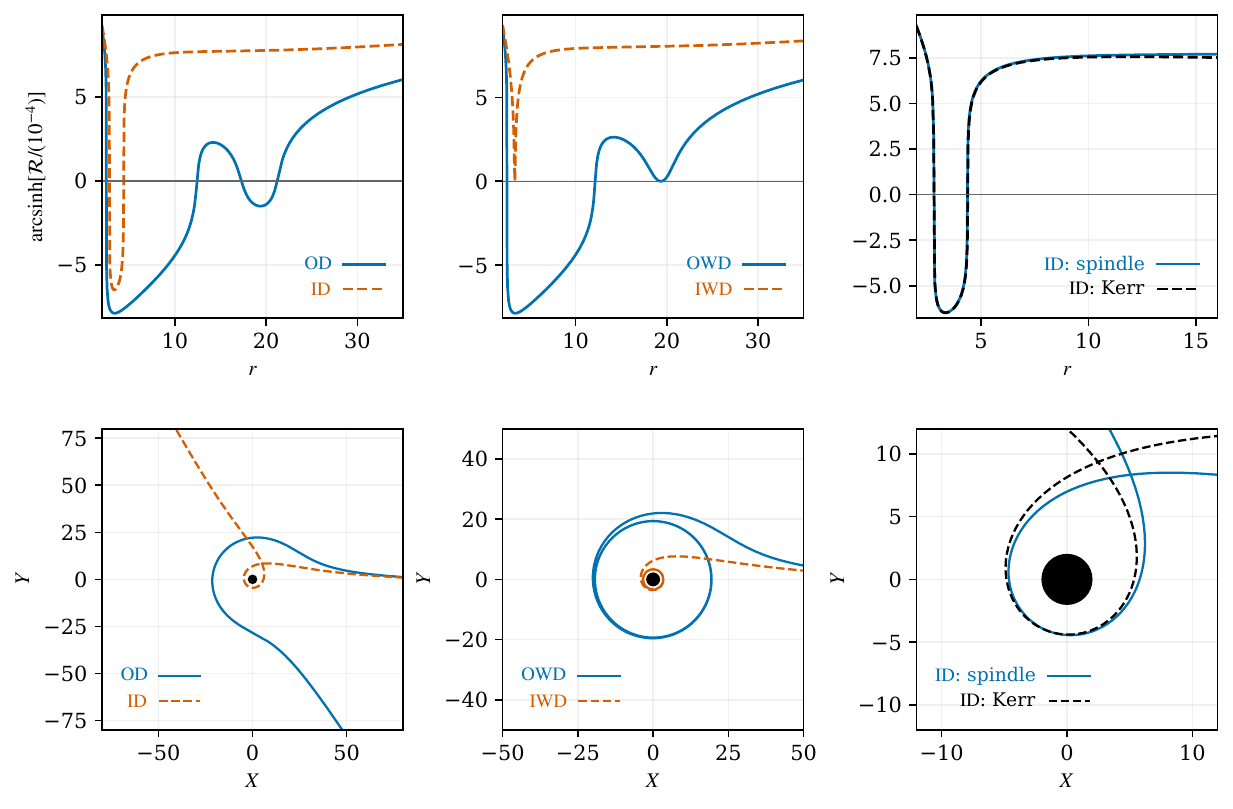}
 \caption{The radial potential and trajectories of deflecting families at $(\chi,s,j)=(0.3,0.1,3.8)$.
Spindle curves use $B=0.01$; the Kerr cases use $B=0$.
Left: OD at $e=e_{\rm out}-10^{-4}$ and ID at $e=1.01$.
Middle: OWD at $e=e_{\rm out}$ and IWD at $e=e_{\rm in}$.
Right: spindle and Kerr ID at $e=1.01$.
}
 \label{fig:channels}
\end{figure*}

Four simple exterior roots of the radial potential divide the radial motion into trapped, bound,
and outer deflecting classes, while the matched Kerr case has only three exterior roots and lacks the additional outer class. As shown in FIG.~\ref{fig:disconnected}, the periodic bound motion is constrained in the region $r_2\leq r\leq r_3$, while a disconnected outer
deflecting ($\orb{OD}$) motion appears in the region $r\geq r_4$. However, as shown in FIG.~\ref{fig:channels}, this deflecting motion in the region $r\geq r_4$ is different than that in Kerr spacetime. The OD turning point emerges when the outer double root $\orbitCout$ splits. For Kerr-type deflection, the turning point emerges only from the inner double root $\orbitCin$. Thus we denote the latter one as inner deflecting ($\orb{ID}$) motion.

As the deflecting turning points coalesce with their neighboring simple roots, the limiting trajectories OD and ID asymptotically approach the corresponding unstable circular orbit $\orbitCout$ and $\orbitCin$. We call the two limits outer whirling deflecting (OWD) and inner whirling deflecting (IWD) orbits, respectively. Nearby deflecting trajectories accumulate increasingly
many whirls before returning. The inner spindle and Kerr examples in
FIG.~\ref{fig:channels} remain similar near their turning points.

\begin{figure*}[tp]
 \includegraphics[width=0.99\textwidth]{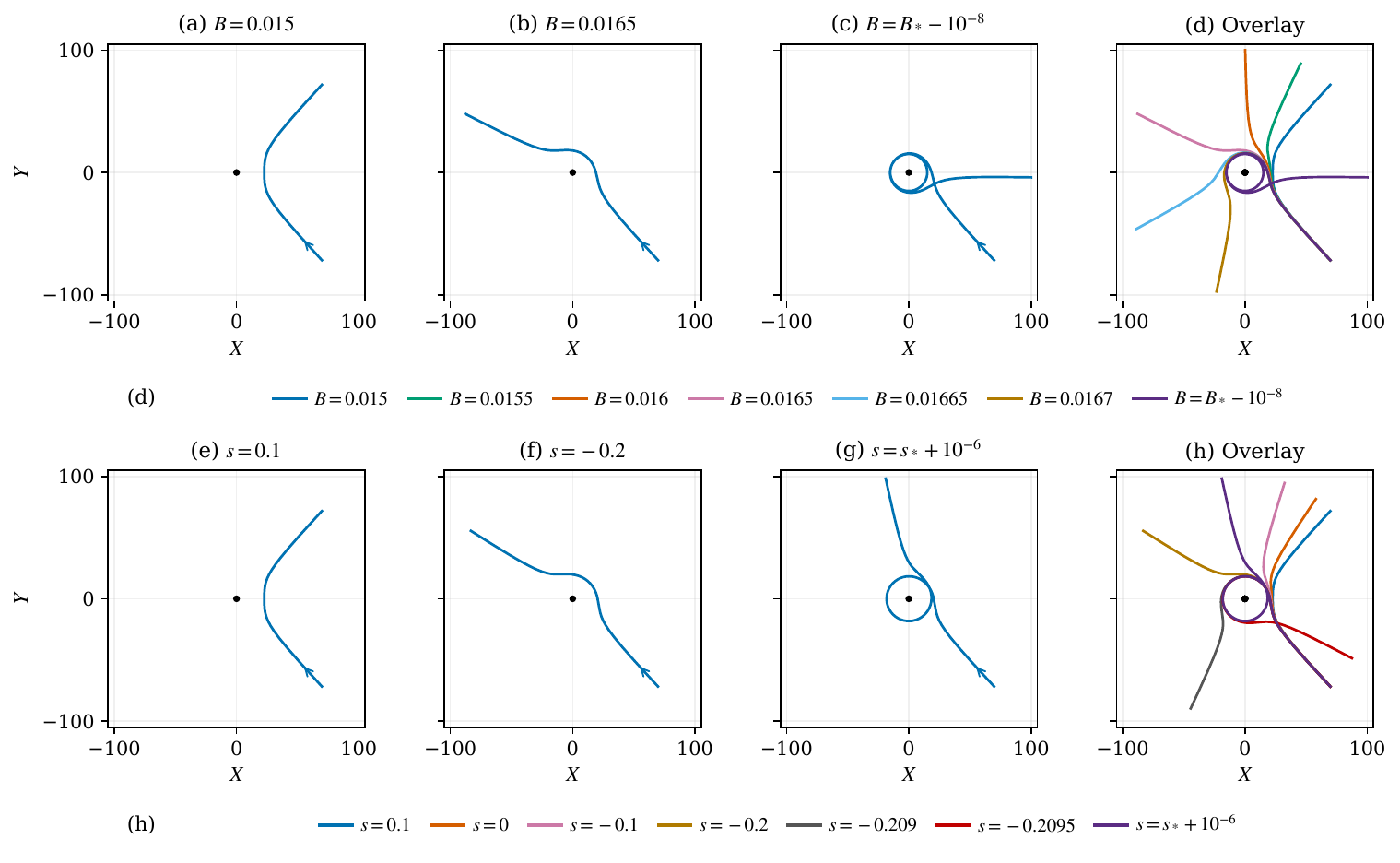}
 \caption{OD trajectories at fixed
$(\chi,e,j)=(0.3,0.94,3.2)$, $r_0=100$, and $\phi_0\approx-0.799$.
Top ($s=0.1$): (a)--(c) use $B=0.015,0.0165,B_*-10^{-8}$;
(d) adds $B=0.0155,0.016,0.01665,0.0167$.
Bottom ($B=0.015$): (e)--(g) use $s=0.1,-0.2,s_*+10^{-6}$;
(h) adds $s=0,-0.1,-0.209,-0.2095$.
$B_*$ and $s_*$ denote the critical values of the emergence of $\orbitCout$ at the
fixed conserved charges. Arrows indicate incoming motion, and black dots mark the black holes.}
 \label{fig:OD-fixed-charge}
\end{figure*}

In FIG.~\ref{fig:OD-fixed-charge}, we show that increasing $B$ or decreasing $s$ enhances the
accumulated azimuthal phase, and thus could transform the OD orbits into the OWD orbits. The critical values $B_*,s_*$ are obtained by solving $\Rcal=\Rcal_{,r}=0$ with the conserved orbital charges held fixed. 
The superposed trajectories show that a small change in the deformation or spin can produce a large change in the outgoing direction.

Besides, beyond the difference in turning-point location, OD and ID trajectories also exhibit distinct bending geometries near the black hole. Whereas ID orbits always bend toward the black hole around their inner turning points, OD orbits could bend away from the black hole, appearing convex toward the origin with a small accumulated phase. Such OD trajectories are typically repulsive-like deflections, which implicates that the gravity in this region could behave as a repulsive effect.

\clearpage
\subsection{Repulsive effects of the spindle deformation}
\label{sec:repulsion}

Several of the OD trajectories discussed above turn back with
little change in azimuth. Does this turn occur where gravity
becomes repulsive? To isolate the effect of the geometry, we
consider spinless particles on the equatorial plane.

In a static spacetime the direction of gravity can be inferred
from the external force needed to hold a particle at rest
\cite{Liu:2024pui,Costa:2012cw}. Around a rotating black hole, a
particle held at fixed $\phi$ generally carries angular momentum.
We instead hold a zero-angular-momentum observer (ZAMO) at fixed
$r$. Since $n_\phi=g_{t\phi}n^t+g_{\phi\phi}n^\phi=0$, the
observer rotates with the local angular velocity
\begin{equation}
 \omega_Z=\frac{n^\phi}{n^t}=-\frac{g_{t\phi}}{g_{\phi\phi}} .
 \label{eq:rep-omega}
\end{equation}
We take the outward radial direction to be positive. The radial component
$a^{\hat r}$ of the ZAMO's four-acceleration equals the external force per
unit mass required to keep a spinless particle at rest relative to the ZAMO.
We define the effective radial force per unit mass in this frame as
$f_Z^{\hat r}=-a^{\hat r}$~\cite{Jantzen:1992rg,Bini:2014xyr}. This gives
\begin{equation}
 f_Z^{\hat r}=-\frac{1}{2\sqrt{g_{rr}}}\,
 \partial_r\ln\!\left(\frac{g_{t\phi}^2}{g_{\phi\phi}}-g_{tt}\right).
 \label{eq:rep-field}
\end{equation}
We give the derivation in Appendix~\ref{app:rep}, including the
static limit. If the observer must be supported against infall,
$f_Z^{\hat r}<0$. If the observer must be held back from moving
outward, $f_Z^{\hat r}>0$. We refer to these regions as attractive
and repulsive, respectively.

\begin{figure*}[tp]
 \centering
 \includegraphics[width=.96\textwidth]{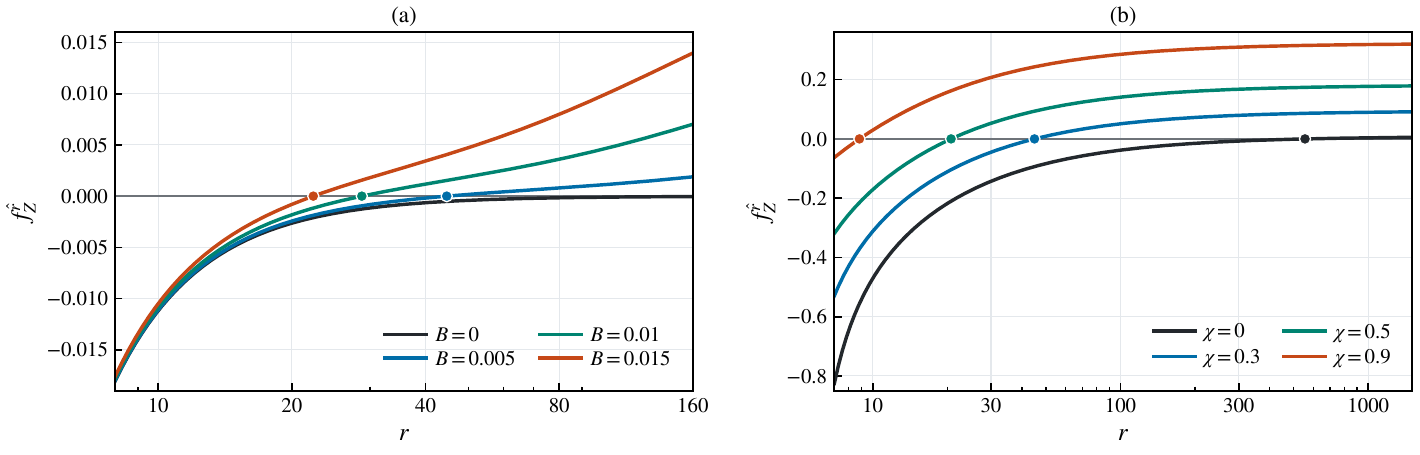}
 \caption{Effective radial force measured by ZAMOs on the equator of
 ML1 ($M=1$, $s=0$). (a) $\chi=0.3$ with $B$ as indicated.
 (b) $B=0.38$ with $\chi$ as indicated. Dots mark the equilibrium
 radii $r_Z$. Both radial axes are logarithmic.}
 \label{fig:rep-field}
\end{figure*}

In Kerr, $f_Z^{\hat r}$ approaches zero from below as $r$ increases. As shown in
FIG.~\ref{fig:rep-field}(a),  a weak
deformation has little effect near the black hole, but $f_Z^{\hat r}$
changes sign at a larger radius $r_Z$. At $r_Z$, the ZAMO needs
no external force and follows a radially unstable circular geodesic with
$j=0$. For the stronger deformation in
FIG.~\ref{fig:rep-field}(b), increasing the black hole spin
brings this equilibrium much closer to the horizon.

For the spinless OD orbit discussed above, we find numerically
that the particle crosses the repulsive region and turns back
in the attractive region ($r<r_Z$). The OD turning point arises
when the double root at $r_*^{\rm out}$ splits. Is the outer
unstable circular orbit itself confined to the attractive region?

\begin{figure*}[tp]
 \centering
 \includegraphics[width=.96\textwidth]{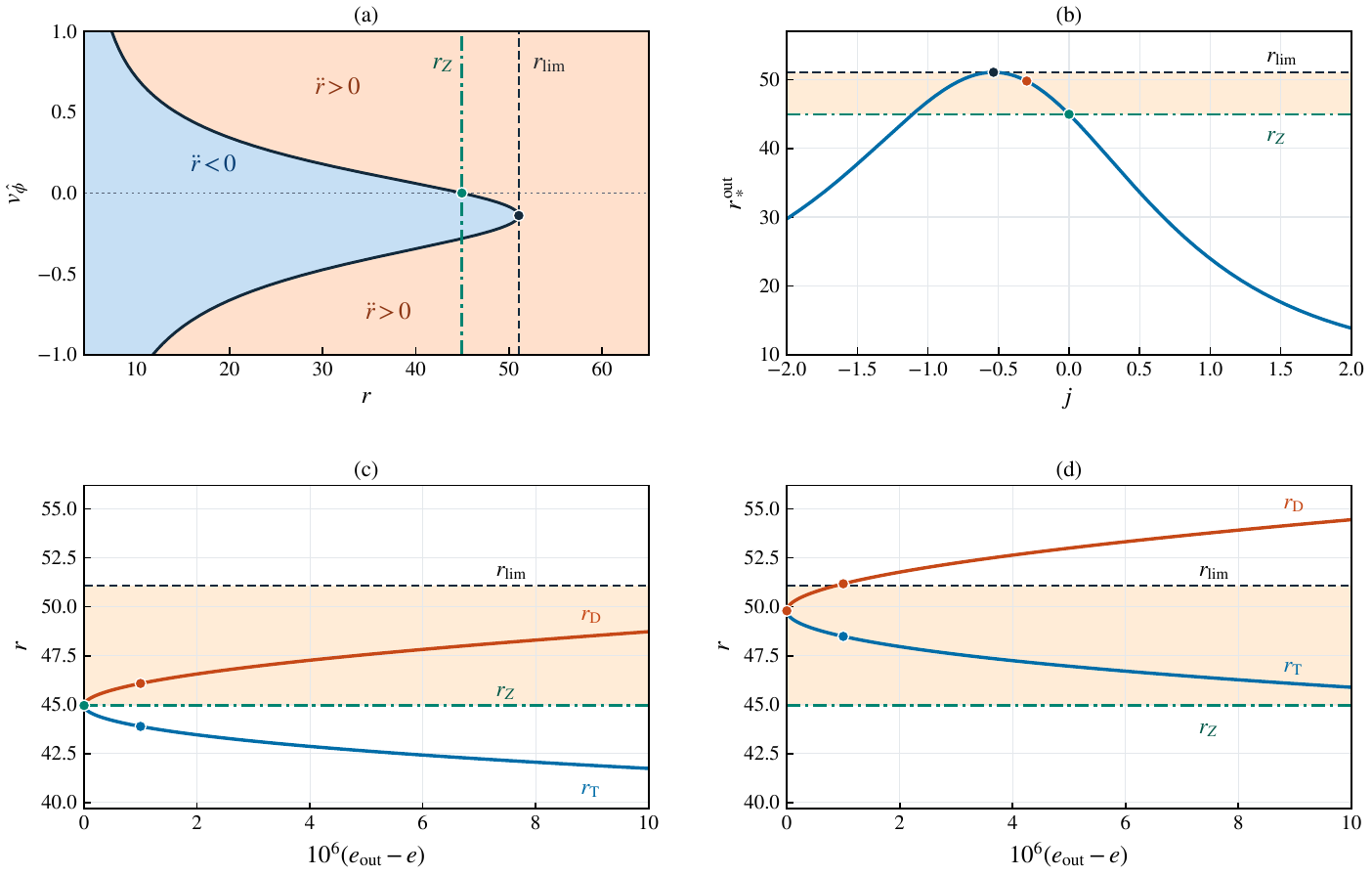}
 \caption{Circular geodesics and radial turning points in ML1
 at $M=1$ and $(\chi,B,s)=(0.3,0.38,0)$. All plots refer to
 $\dot r=0$. Here $f_Z^{\hat r}<0$ for $r_+<r<r_Z$ and $f_Z^{\hat r}>0$ for $r>r_Z$. The
largest radius admitting a timelike circular geodesic is $r_{\rm lim}$. (a) Blue denotes $\ddot r<0$ and
 orange $\ddot r>0$. Solid curves give the circular velocities
 relative to the ZAMO. (b) Outer unstable circular radius versus
 $j$. The green ($j=0$) and orange ($j=-0.3$) points give the
 double roots that split in (c) and (d), respectively, into the
 trapped apoapsis $r_{\rm T}$ (blue) and the OD periapsis
 $r_{\rm D}$ (orange). Dots mark $e_{\rm out}(j)-e=10^{-6}$ on
 both branches. Shading in (b)--(d) denotes $r_Z<r<r_{\rm lim}$.}
 \label{fig:rep-turns}
\end{figure*}

Both circular motion and a radial turning point require
$\dot r=0$. The radial geodesic equation then gives
\begin{equation}
 \ddot r=\frac{(u^t)^2}{2g_{rr}}\!
 \left(g_{tt,r}+2\omega g_{t\phi,r}+\omega^2g_{\phi\phi,r}\right),
 \label{eq:rep-turn}
\end{equation}
where $\omega=u^\phi/u^t$ and dots denote proper-time derivatives.
To find the radii at which $\ddot r$ can also vanish, we vary
the azimuthal velocity relative to the local ZAMO,
\begin{equation}
 v_{\hat\phi}=
 \frac{g_{\phi\phi}(\omega-\omega_Z)}
 {\sqrt{g_{t\phi}^2-g_{tt}g_{\phi\phi}}},\qquad |v_{\hat\phi}|<1 .
 \label{eq:rep-speed}
\end{equation}
The outermost circular orbit nearly coincides with $r_Z$ at
small $B$. To resolve the difference, FIG.~\ref{fig:rep-turns}(a)
uses the stronger deformation $B=0.38$ of FIG.~\ref{fig:rep-field}(b)
at $\chi=0.3$. The solid curves give the circular velocities.
On the horizontal dotted line $v_{\hat\phi}=0$, the particle
corotates with the ZAMO and has $j=0$. Substituting
$\omega=\omega_Z$ in Eq.~\eqref{eq:rep-turn} gives
$\sqrt{g_{rr}}\,\ddot r=f_Z^{\hat r}$. The dotted line therefore
meets the upper curve precisely at the equilibrium radius $r_Z$
(green point).

At $r_Z$ a second circular orbit is possible with
$\omega<\omega_Z$ (lower curve). This is a consequence of the
radial variation of frame dragging in Eq.~\eqref{eq:rep-identity}.
Since $\partial_r\omega_Z<0$ here, the term proportional to
$-v_{\hat\phi}\partial_r\omega_Z$ in Eq.~\eqref{eq:rep-local}
acts inward for a particle lagging behind the ZAMO. On the
second orbit it balances the positive term quadratic in
$v_{\hat\phi}$. Just outside $r_Z$ it can overcome both this
term and the outward radial force. A particle with a velocity between
the two curves can therefore reach an apoapsis even where
$f_Z^{\hat r}>0$ (blue region).

The two velocities merge at the outermost circular geodesic
(black point). Its radius $r_{\rm lim}$ is determined by the
vanishing discriminant of Eq.~\eqref{eq:rep-turn} at $\ddot r=0$
\cite{Delgado:2021jxd}:
\begin{equation}
 \mathcal D\equiv(g_{t\phi,r})^2-g_{tt,r}g_{\phi\phi,r},
 \qquad \mathcal D(r_{\rm lim})=0 .
 \label{eq:rep-disc}
\end{equation}

In FIG.~\ref{fig:rep-turns}(b) the two circular velocities at
$r_Z$ correspond to $j=0$ and $j\simeq-1.110$
[Eq.~\eqref{eq:rep-j}]. Between these intersections the outer
unstable circular orbit lies in the repulsive region,
$r_*^{\rm out}>r_Z$. It reaches $r_{\rm lim}$ at $j\simeq-0.535$,
where $0<\omega<\omega_Z$.

In FIG.~\ref{fig:rep-turns}(c) and (d) we lower $e$ from the
circular energy $e_{\rm out}(j)$ at fixed $j$. The double root
of $\mathcal R$ at $r_*^{\rm out}$ splits into two simple roots.
In the two-root notation of Table~I, $r_{\rm T}=r_1$ is the
largest radius of trapped motion and $r_{\rm D}=r_2$ the smallest
radius of OD motion. The two orbits have the same $e$ and $j$
but are separated by a forbidden interval ($\mathcal R<0$).

For $j=0$ the splitting starts at $r_Z$, giving
$r_{\rm T}<r_Z<r_{\rm D}$. For $j=-0.3$ it starts
outside $r_Z$, so both turning points initially lie in the
repulsive region. The inward contribution from
frame dragging dominates at $r_{\rm T}$ but not at $r_{\rm D}$.
The trapped particle therefore falls back while the OD particle
returns to large radii. Only the periapsis can exceed $r_{\rm lim}$:
beyond it $\ddot r>0$ whenever $\dot r=0$ [Appendix~\ref{app:rep}].
Thus a noncircular bound geodesic, including a periodic orbit,
has $r_a<r_{\rm lim}$ whenever this limit is finite.

\begin{figure*}[tp]
 \centering
 \includegraphics[width=.96\textwidth]{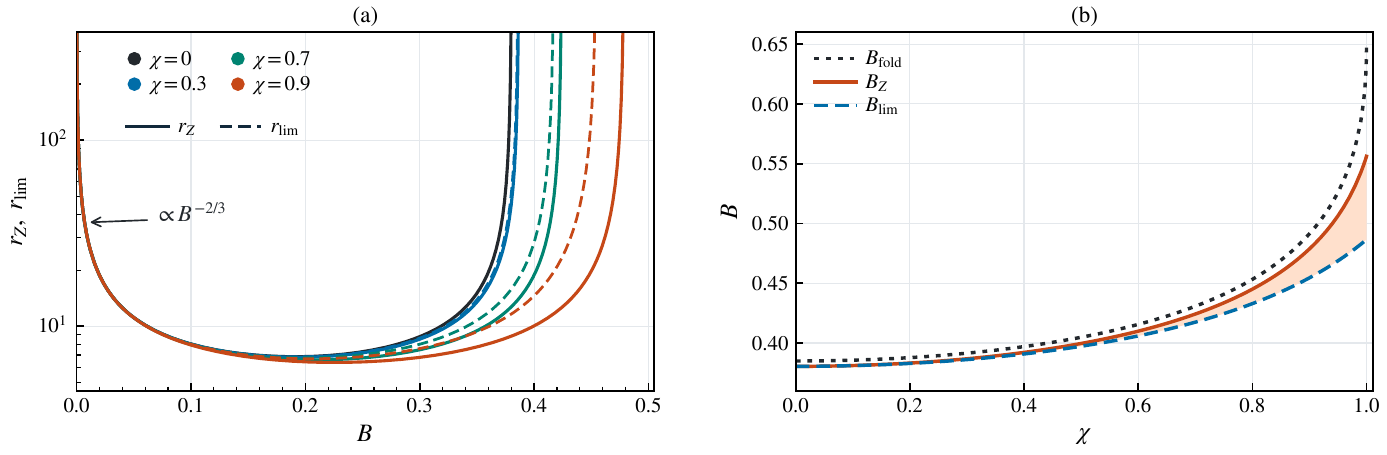}
 \caption{Equilibrium and outer circular motion in ML1
 ($M=1$, $s=0$). (a) $r_Z$ (solid) and $r_{\rm lim}$ (dashed)
 at fixed $\chi$. The curves coincide for $\chi=0$.
 (b) Deformations at which the two radii diverge and the first
 fold of the black hole parameter map. In the shaded interval
 $r_Z$ remains finite while circular geodesics extend to
 arbitrarily large coordinate radii.}
 \label{fig:rep-limits}
\end{figure*}

FIG.~\ref{fig:rep-limits}(a) tracks the two radii as $B$ varies.
Both recede to infinity as
$r/M\sim 2^{1/3}(BM)^{-2/3}$ in the Kerr limit. As $B$ increases,
both radii first move inward and then turn outward. In the static
case they coincide. For a rotating black hole $r_Z<r_{\rm lim}$
when both are finite. The separation is most apparent on the
rising branches, as in FIG.~\ref{fig:rep-turns}.

For nonzero spin the outer limit of circular motion recedes to
infinity at $B_{\rm lim}$, before the equilibrium radius does
so at $B_Z$ [FIG.~\ref{fig:rep-limits}(b)]. The corresponding
conditions are derived in Appendix~\ref{app:rep},
Eq.~\eqref{eq:rep-thresholds}. Between these two values the
effective radial force points outward at large radii, yet circular motion is still
possible there. For $B_Z\leq B<B_{\rm fold}$ the effective radial force points
inward throughout the finite equatorial exterior. The repulsive region thus disappears while the
black hole parameters are still on the Kerr-connected branch.

\section{Spinning particle motion in ML2}
\label{sec:solution-II-comparison}

The two Ricci-flat geometries have distinct electromagnetic origins.
Ma and L\"u obtained ML1 by demagnetizing the original
Kerr--Bertotti--Robinson black hole, which carries an electric
charge, and ML2 by demagnetizing its uncharged counterpart,
the genuine Kerr--Bertotti--Robinson black hole~\cite{Ma:2026otg,Ma:2026gdn}.
In both vacuum solutions $B$ survives as a parameter of the geometry.
The two black hole branches considered here share the Kerr limit
as $B\to0$. Even at nonzero $B$, their static metrics describe the
same local geometry in different radial coordinates.

For a rotating black hole the situation is different. In the
perturbative analysis of Ma and L\"u, the conditions for matching
the two metrics by a change of the radial and polar coordinates
become inconsistent at order $B^2$~\cite{Ma:2026gdn}. Some features
of ML2, such as the distant ergoregions near the rotation
axis, lie beyond the reach of an equatorial orbit. Can a spinning
particle confined to the equatorial plane nevertheless distinguish
the two geometries? Through its coupling to curvature, the particle
spin probes how the two vacuum deformations modify the orbital
motion around a rotating black hole.

\subsection{Distinguishing the two geometries by their orbits}

The static limit illustrates why a difference in coordinate radii
alone can be misleading. We therefore ask whether the same $e$ and
$j$ admit the same types of motion and, for a returning orbit, how
much azimuth the particle accumulates between the two crossings of
the launch circle. We fix $M$, $\chi$, $B$ and $s$ within each pair
and use the Killing frames specified for the two solutions.

\begin{figure*}[t]
\includegraphics[width=.995\textwidth]{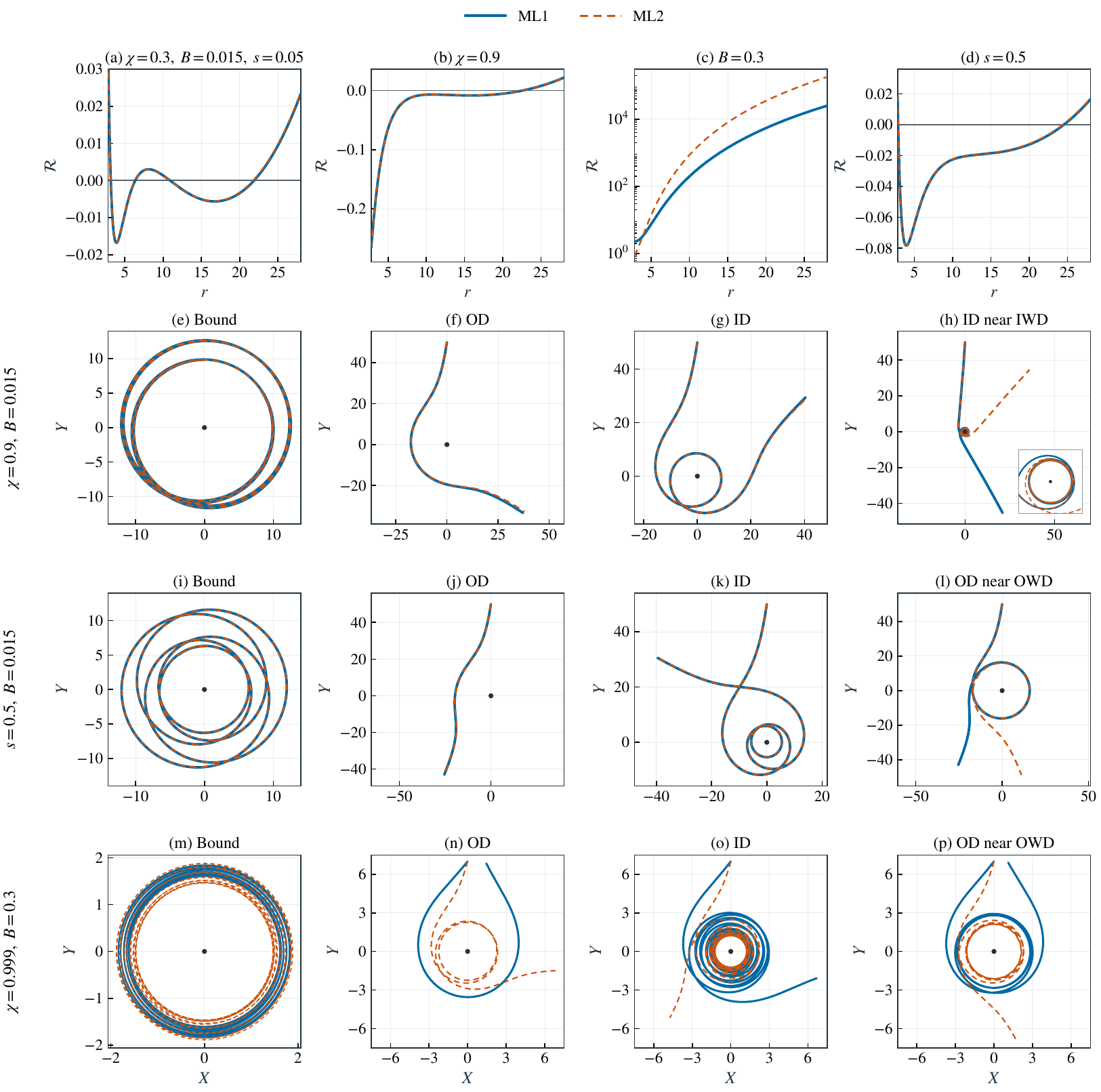}
\caption{Radial potentials and equatorial trajectories in ML1
(blue solid) and ML2 (orange dashed). (a--d) $(e,j)=(0.941,3.3)$.
Only the indicated parameter changes from (a) to each of (b--d).
Plot (c) has a logarithmic ordinate. (e--h)
$(\chi,B,s,j)=(0.9,0.015,0.05,3.3)$, with
$e=0.9445$ in (e,f) and $0.946$ in (g). (i--l)
$(\chi,B,s,j)=(0.3,0.015,0.5,3)$, with $e=0.944$ in (i,j)
and $0.946$ in (k). In (h,l), with $e\simeq e_{\rm in}^{\rm ML2}-10^{-9}$ in (h) and $e\simeq e_{\rm out}^{\rm ML2}-10^{-6}$ in (l).
(m--p) $(\chi,B,s,j)=(0.999,0.3,0.05,1.43)$, with $e=0.699$
in (m,n), $0.702$ in (o), and $e=e_{\rm out}-10^{-5}$ separately
in each metric in (p). We plot $X=r\cos\phi$, $Y=r\sin\phi$
with $\phi_0=\pi/2$.
Bound orbits start at periapsis and cover two radial cycles in
(e,i) and one in (m).}
\label{fig:mlpair-spin-orbits}
\end{figure*}

FIG.~\ref{fig:mlpair-spin-orbits} shows the radial potentials at fixed
$e$ and $j$ in the first row and representative trajectories in the
remaining rows. For weak deformation the two potentials nearly
coincide. Increasing either the black hole spin or the particle spin
can remove the bound interval at the chosen $e$ and $j$, but the
change is much the same in both spacetimes as shown in FIG.~\ref{fig:mlpair-spin-orbits}(a,b,d).

The same close agreement is apparent in the orbits. Choosing $e$
and $j$ in the common four-root region gives bound motion between
$r_2$ and $r_3$ and OD with a turning point at $r_4$. As $e$ increases past $e_{\rm out}$, the two outer roots disappear,
allowing a particle moving inward from large radii to reach the inner
turning point. In the two
weakly deformed examples the curves for each of these three types
of motion almost overlap as shown in FIG.~\ref{fig:mlpair-spin-orbits}(e--g,i--k).

The outgoing trajectories separate near the whirling limits as shown in FIG.~\ref{fig:mlpair-spin-orbits}(h,l). Here the incoming particle spends much of its
encounter close to an unstable circular orbit. As two radial roots
approach one another, $u^r$ becomes small in the vicinity of the
circle while $u^\phi$ remains nonzero. The contribution of this
region to the integral of $\mathrm{d}\phi/\mathrm{d} r=u^\phi/u^r$ grows rapidly.
Even a small shift in the critical energy can then produce a large
change in the azimuth at which the particle returns. In both plots, we use the same energy $e$ in ML1 and ML2. In (h), $e$
lies closer to $e_{\rm in}$ in ML2 than in ML1. In (l), the same holds for
$e_{\rm out}$. If instead we place the two orbits equally
far below their respective critical energies, the difference in
return phase nearly disappears.

For stronger deformation the potentials separate over a broad
range of radii, most visibly at large $r$ in
FIG.~\ref{fig:mlpair-spin-orbits}(c). Both potentials remain positive
in this example. A large difference in $\mathcal{R}$ by itself therefore
says little about whether the particle turns. What matters for
bound motion is whether the two unstable circular orbits still
enclose a stable branch.

In FIG.~\ref{fig:mlpair-spin-orbits}(c), the black hole spin $\chi=0.3$ lies below
the critical value for prograde bound motion in both
spacetimes. At fixed $BM=0.3$ and $s=0.05$, solving
Eq.~(44) gives the critical spins
$\chi_M\simeq0.992684$ for ML1 and
$\chi_M\simeq0.994364$ for ML2.
Between these two critical spins, prograde bound motion
is possible only in ML1. As $\chi$ increases further,
the bound region also appears in ML2.
At $\chi=0.999$, the two bound regions overlap in the
$(j,e)$ plane. The last row
of FIG.~\ref{fig:mlpair-spin-orbits} shows the resulting orbits.
At the same $e$ and $j$, the bound orbit spans a wider radial
interval in ML2, while the OD orbit turns farther in and
whirls more around the black hole such as (m,n). The ordering
reverses for ID in (o). Here $e=0.702$ exceeds $e_{\rm out}$ in both spacetimes, but
$e-e_{\rm out}$ is smaller in ML1 than in ML2. The particle
therefore whirls more in ML1 as it passes the outer unstable
orbit on its way in and again on its way out.

Unlike the weakly deformed examples, the two OD orbits in (p)
remain distinct even when $e_{\rm out}-e$ is the same in both
metrics. Their return phases still differ by more than a full
revolution when we also match the proper circumferences of the
launch circles. Thus the deformation changes both the location of
the whirling behavior near the turning point, and the azimuth accumulated along the orbit.

\subsection{Comparison of the repulsive regions}
Does the repulsive region also disappear at large $B$ in
ML2? At fixed $M$, $\chi$, and $B$, we compare $f_Z^{\hat r}$ on the equatorial
plane of each spacetime using its own radial coordinate.
The distinction between the two coordinates matters even in the
static limit: $r_{\rm I}\to\infty$ maps to a finite
$r_{\rm II}=1/(B^2\mu)$, as follows from the static map in
Eq.~\eqref{eq:static-map}.

\begin{figure*}[tp]
 \centering
 \includegraphics[width=.97\textwidth]{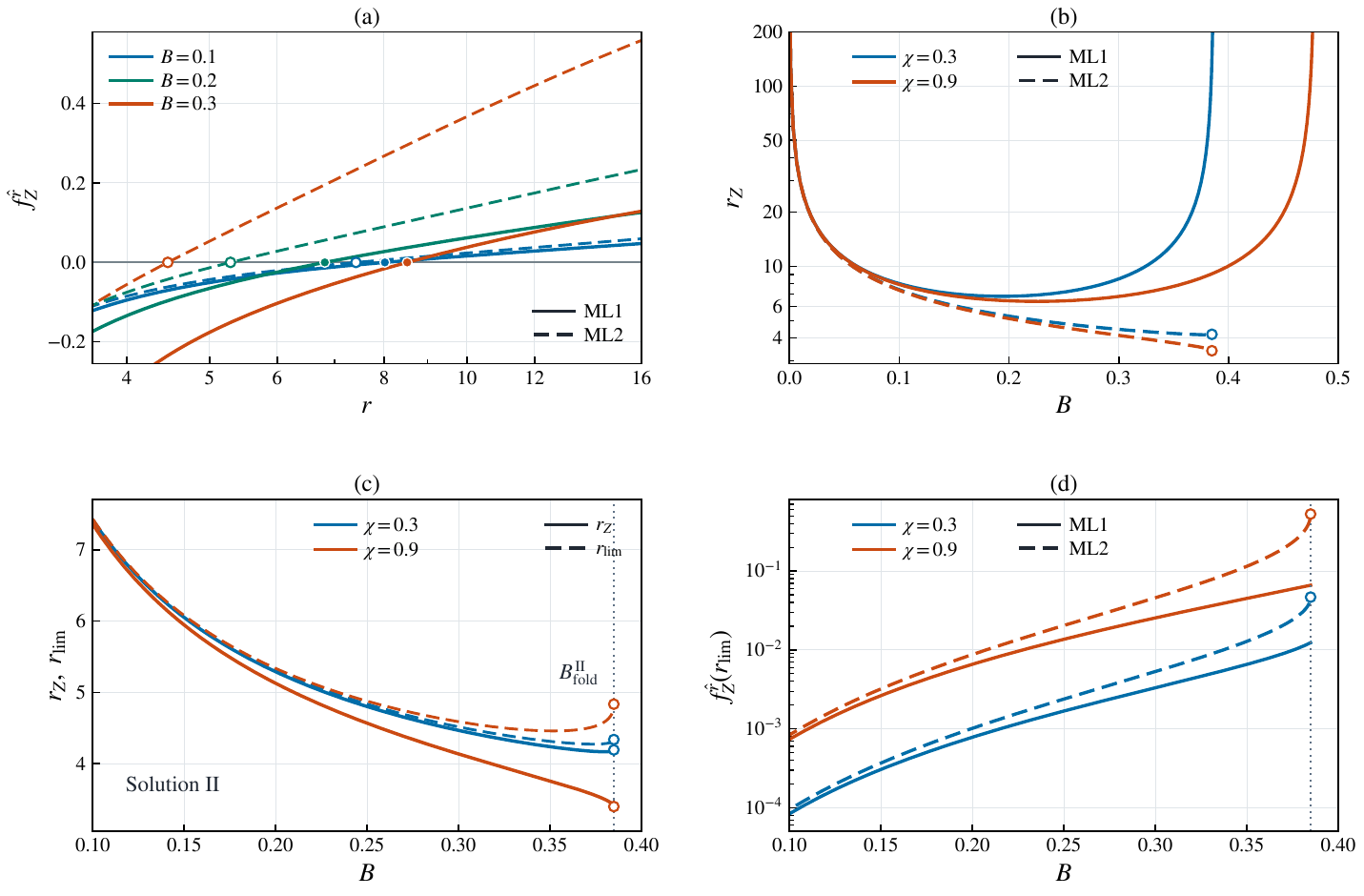}
 \caption{Equatorial radial force $f_Z^{\hat r}(r)$ and circular geodesics for
 $M=1$ and $s=0$. In (a), (b), and (d), solid and dashed curves
 denote ML1 and ML2, respectively.
 (a) $f_Z^{\hat r}(r)$ at $\chi=0.3$ for the indicated $B$.
 Circles mark the equilibrium radii $r_Z$ at which $f_Z^{\hat r}=0$. (b) Equilibrium radii in the two
 radial coordinates for $\chi=0.3$ and $0.9$.
 (c) $r_Z$ (solid) and $r_{\rm lim}$ (dashed) in ML2.
 (d) $f_Z^{\hat r}(r_{\rm lim})$ in each spacetime over the common range of
$B$. Plots (c) and (d)
 use the same spins as (b). Open endpoints in (b)--(d) are
 limits as $B$ approaches the first fold of ML2.}
 \label{fig:rep-pair}
\end{figure*}

As shown in FIG.~\ref{fig:rep-pair}, $f_Z^{\hat r}$ changes from
negative to positive as $r$ increases in both ML1 and ML2.
The coordinate values of $r_Z$ in ML1 and ML2 nearly
coincide at small $B$ and separate as $B$ increases. In ML1 the zero recedes to infinity.
In ML2 both radii remain finite up to the fold
$B_{\rm fold}^{\rm II}=2/(3\sqrt{3})$. Near it a higher spin
brings $r_Z$ inward but shifts $r_{\rm lim}$ outward.

Indeed, expanding the metric of ML2 in $1/r$ gives
\begin{equation}
 \lim_{r\to\infty} (Br)^4\mathcal D
 =-\frac{4h^2}{k^4}<0,\qquad B>0 ,
 \label{eq:rep-II-limit}
\end{equation}
where $k=1+B^2\mu^2$ and $h=\sqrt{1-a^2B^2k}$
are defined in Eq.~\eqref{eq:II-functions}. At sufficiently large $r$ the quadratic in Eq.~\eqref{eq:rep-turn}
is positive in the static limit and cannot change sign with spin
while the discriminant remains negative. The radial force still points
outward and no circular motion is possible there. Thus neither
$B_Z$ nor $B_{\rm lim}$ occurs at positive $B$ on this branch.

At each spacetime's own $r_{\rm lim}$, a ZAMO needs an inward force to
remain at fixed radius. FIG.~\ref{fig:rep-pair}(d) shows its magnitude per unit mass,
$f_Z^{\hat r}(r_{\rm lim})$. For both values of $\chi$, this quantity is
larger in ML2, with the greatest difference near its fold.

\clearpage

\section{Conclusions}
\label{sec:conclusion}
In this work, we have investigated the effects of vacuum spindle deformations on the equatorial motion of spinning test particles in two Ricci-flat spacetimes obtained by demagnetizing the original and genuine KBR black holes. We find that the spindle deformation can give rise to an additional branch of unstable circular orbits, allowing bound and outer deflecting orbits to coexist at the same energy, total angular momentum, and particle spin. It also gives rise to outer homoclinic and heteroclinic orbits. These novel orbital structures persist in the spinless limit, whereas they are absent for equatorial timelike geodesics in Kerr and both KBR spacetimes.

As the spindle deformation increases, the ISCO and OSCO eventually merge, leading to the disappearance of stable circular motion and the associated bound orbits. The critical deformation depends primarily on the black hole spin and is only weakly affected by the particle spin. Furthermore, the spindle deformation can induce an outer repulsive region, as characterized by the reversal of the effective radial gravitational force measured by zero-angular-momentum observers. Interestingly, frame dragging allows circular geodesics to exist even within this region.

The two Ricci-flat geometries also exhibit distinct orbital properties. For weak deformations, their differences become appreciable mainly near the whirling limit. For rapidly rotating black holes with strong deformations, however, the two geometries can differ even in the existence of stable bound orbits. Moreover, the outer repulsive region can disappear in ML1 but persists in ML2 throughout the parameter range investigated.

Our results may have implications for pulsar timing in
binary systems consisting of a millisecond pulsar and a
supermassive black hole. The spindle deformation can
modify the allowed range of bound motion and the
periastron advance of eccentric orbits, potentially
affecting the arrival times of radio pulses. Since
these orbital effects persist in the spinless limit,
they may remain relevant even for systems with an
extreme mass ratio. It would be interesting to combine
the orbital dynamics studied here with the propagation
of electromagnetic signals in the corresponding
spacetimes and investigate whether pulsar timing can
distinguish the effects of an external magnetic field
from those of an intrinsic deformation of the vacuum
geometry.

\begin{acknowledgments}
This work is supported by National Natural Science Foundation of China Grant No.\ 12447134.
Y. L. is financially supported by the National Natural Science Foundation of China under
Grant No.\ 12605122, Natural Science Foundation of Shandong Province under Grant No.\
ZR2023QA133 and Yantai University under Grant No.\ WL22B218.
H.-D.L. is also supported by the Postdoctoral Innovation Project of Shandong Province
SDCX-ZG-202503036.
S.L. is supported in part by the National Natural Science Foundation of China (No. 12105098, No. 12481540179) and the Natural Science Foundation of Hunan Province (No. 2022JJ40264), and by the Excellent Young Scholars Program of the Hunan Provincial Department of Education under Grant No. 25B0092. 
\end{acknowledgments}

\appendix
\section{Radial support and the outer circular orbit}
\label{app:rep}

\subsection{Support acceleration and radial turns}

The ZAMO four-velocity follows from $n_\phi=0$ and
$n^\mu n_\mu=-1$:
\begin{equation}
 n^\mu=\frac{(1,0,0,\omega_Z)}
 {\sqrt{g_{t\phi}^2/g_{\phi\phi}-g_{tt}}}.
 \label{eq:rep-zamo}
\end{equation}
Since the metric is independent of $t$ and $\phi$, the radial
component of $a^\mu=n^\nu\nabla_\nu n^\mu$ is
\begin{align}
 a^r
 &=-\frac{(n^t)^2}{2g_{rr}}\!
  \left(g_{tt,r}+2\omega_Z g_{t\phi,r}
                       +\omega_Z^2 g_{\phi\phi,r}\right)\nonumber\\
 &=\frac{1}{2g_{rr}}\partial_r
    \ln\!\left(\frac{g_{t\phi}^2}{g_{\phi\phi}}-g_{tt}\right).
 \label{eq:rep-support}
\end{align}
The second line uses Eq.~\eqref{eq:rep-omega}. The local component
$f_Z^{\hat r}=-\sqrt{g_{rr}}\,a^r$ gives
Eq.~\eqref{eq:rep-field}. For $g_{t\phi}=0$ it reduces to
$-\partial_r\ln(-g_{tt})/(2\sqrt{g_{rr}})$, the force inferred
from a static case. A rigid change $\phi\to\phi-\omega_0t$
shifts $\omega_Z$ by $-\omega_0$ but leaves the quantity inside
the logarithm unchanged.

For a spinless particle $p^\mu=mu^\mu$, and $\tau$ is proper
time. In the ZAMO frame the time and azimuthal components are
\begin{align}
 u^{\hat t}&=-n_\mu u^\mu
  =u^t\sqrt{g_{t\phi}^2/g_{\phi\phi}-g_{tt}},\nonumber\\
 u^{\hat\phi}&=\frac{u_\phi}{\sqrt{g_{\phi\phi}}}
   =\sqrt{g_{\phi\phi}}\,(u^\phi-\omega_Zu^t).
\end{align}
Taking their ratio gives Eq.~\eqref{eq:rep-speed}. At a radial turn
$u^{\hat t}=(1-v_{\hat\phi}^2)^{-1/2}$, so that
\begin{equation}
 j=\frac{\sqrt{g_{\phi\phi}}}{M}
 \frac{v_{\hat\phi}}{\sqrt{1-v_{\hat\phi}^2}} .
 \label{eq:rep-j}
\end{equation}
Substitution into Eq.~\eqref{eq:rep-turn} yields
\begin{align}
 \sqrt{g_{rr}}(1-v_{\hat\phi}^2)\ddot r
 &= f_Z^{\hat r}
 +\frac{v_{\hat\phi}^2}{2\sqrt{g_{rr}}}
        \partial_r\ln g_{\phi\phi}\nonumber\\
 &\quad-\frac{v_{\hat\phi}\,g_{\phi\phi}\,\partial_r\omega_Z}
 {\sqrt{g_{rr}(g_{t\phi}^2-g_{tt}g_{\phi\phi})}} .
 \label{eq:rep-local}
\end{align}
Only the last term changes sign when the local velocity is
reversed. At $j=0$ the sign of the turn is fixed by the radial
force alone. For $j=0$ and $\dot r=0$, Eq.~\eqref{eq:rep-local} reduces to
\begin{equation}
    \sqrt{g_{rr}}\,\ddot r=f_Z^{\hat r}.
\end{equation}
At $r_Z$, the ZAMO follows a circular geodesic.
This orbit is radially unstable because $\ddot r<0$
just inside $r_Z$ and $\ddot r>0$ just outside it.

\subsection{The two boundaries in ML1}

At $r_Z$, the bracket in Eq.~\eqref{eq:rep-support} vanishes.
Eliminating $g_{tt,r}$ from Eq.~\eqref{eq:rep-disc} then gives
\begin{equation}
 \mathcal D(r_Z)=\left.
   g_{\phi\phi}^2(\partial_r\omega_Z)^2\right|_{r_Z}.
 \label{eq:rep-identity}
\end{equation}
Thus the two circular velocities are still distinct at equilibrium
when the dragging rate varies with radius. In a static spacetime
the two conditions coincide wherever $g_{\phi\phi,r}>0$.

To locate the outer boundary in ML1, set
$\zeta=Br/(1+\Omega_0)$ and $\eta=B\mu/I_1$ for $B>0$.
The coordinate $r=2\zeta/[B(1-\zeta^2)]$ increases with $\zeta$
and spatially large $r$ corresponds to $\zeta\to1$.
The equatorial metric gives
\begin{align}
 \mathcal D&=-\frac{8\lambda_1^2 I_2}{B^2P_0^2}
 \left(\frac{\mathrm d\zeta}{\mathrm dr}\right)^2
 \frac{H(\zeta)}{\zeta(1+\zeta^2)^3},\nonumber\\
 H(\zeta)&=4(1-\eta^2)\zeta^3+\eta(3\zeta^4-6\zeta^2-1).
 \label{eq:rep-outer}
\end{align}
The coefficients of $H$ have one sign change, and
$H(\eta)=-\eta(1+\eta^2)^2<0$. Its unique positive root
$\zeta_{\rm lim}$ therefore exceeds $\eta$ and lies at finite
radius if $H(1)>0$. There the common circular tangent
$k_*=\partial_t-(g_{t\phi,r}/g_{\phi\phi,r})\partial_\phi$
is timelike, since
\begin{equation}
 g(k_*,k_*)=-\frac{4\lambda_1^2 I_2}{(1+\alpha)^2}
 \frac{(\zeta-\eta)(1+\eta\zeta)}{\zeta(1+\zeta^2)^2}<0 .
\end{equation}
Beyond it $\mathcal D<0$. Moreover,
\begin{equation}
 \partial_\zeta g_{\phi\phi}=
 \frac{2(1+\alpha)^2\zeta}{B^2P_0^2}
 +\frac{\kappa^2 I_2 H(\zeta)}{\zeta^2(1+\zeta^2)^3}>0 ,
\end{equation}
so the quadratic in Eq.~\eqref{eq:rep-turn} is positive for
every angular velocity. This proves the upper bound on
apoapsis and, by Eq.~\eqref{eq:rep-identity}, on $r_Z$.

For $r_Z$ we solve
$\partial_\zeta(g_{t\phi}^2/g_{\phi\phi}-g_{tt})=0$.
At weak deformation both root equations give
$\zeta^3\sim\eta/4$ and $\eta\sim BM$. At the other end of
the curves, setting $\zeta=1$ in the two equations gives
\begin{align}
 B_{\rm lim}: \quad &\eta^2+\eta-1=0,\nonumber\\
 B_Z:\quad &\eta^2+\eta-1=
 \frac{(1-\alpha)(1+2\alpha+\alpha^2\eta^2)^2}
      {4\alpha^2(1+\alpha)} .
 \label{eq:rep-thresholds}
\end{align}
Here $\alpha=\sqrt{1-B^2a^2}$ and the two conditions are
evaluated along the same fixed-$\chi$ branch of the charge map.
The right-hand side of the second equation vanishes in the
static limit and is positive for rotation.

\bibliography{refs}
\end{document}